\documentclass[11pt]{article}

\usepackage[english]{babel}

\usepackage[utf8]{inputenc}
\usepackage[T1]{fontenc}
\usepackage{microtype}
\usepackage{moresize}

\usepackage{csquotes,textcase,xspace}

\usepackage{geometry}
\usepackage{setspace}
\usepackage{graphicx}
\usepackage{xcolor}
\usepackage[font=small,labelfont=bf,labelsep=space]{caption}
\usepackage{subfigure}
\addto\captionsenglish{}
\addto\captionsenglish{}
\definecolor{JoliBleu}{rgb}{0,0.55,0.55}
\definecolor{JoliVert}{rgb}{0.15,0.6,0}
\definecolor{JoliRouge}{rgb}{0.86,0.08,0}
\definecolor{JoliJaune}{rgb}{1,0.75,0}
\definecolor{JoliGris}{rgb}{0.52,0.52,0.51}
\definecolor{myblue}{RGB}{26, 77, 116}
\definecolor{myorange}{RGB}{181, 116, 30}
\definecolor{mydarkorange}{RGB}{166, 88, 0}
\definecolor{mygreen}{RGB}{21, 124, 80}
\definecolor{myblack}{RGB}{43, 65, 82}
\definecolor{myred}{rgb}{0.5, 0.0, 0.13}

\usepackage{titlesec}
\titleformat{\section}[block]{\Large\boldmath\bfseries}{\thesection}{1em}{}
\titleformat{\subsection}[block]{\large\boldmath\bfseries}{\thesubsection}{0.5em}{}
\usepackage{appendix}

\makeatletter

\@addtoreset{equation}{section}
\makeatother

\usepackage[bottom]{footmisc}
\usepackage{fancyhdr}

\usepackage{titletoc}
\usepackage{cite}
\usepackage{hyperref}
\hypersetup{colorlinks=true,
        pdfstartview=FitV,
        linkcolor= mydarkorange,
        citecolor= mydarkorange,
        urlcolor= JoliGris!60!black,
        hypertexnames=false,
        linktoc=page}

\usepackage{tikz}
\usetikzlibrary{calc}
\usetikzlibrary{backgrounds}
\usetikzlibrary{decorations.pathreplacing,calligraphy}
\usetikzlibrary{decorations.markings,arrows.meta,positioning,calc,patterns}
\newlength{\hatchspread}
\newlength{\hatchthickness}
\newlength{\hatchshift}
\newcommand{\hatchcolor}{}
\tikzset{hatchspread/.code={\setlength{\hatchspread}{#1}},
         hatchthickness/.code={\setlength{\hatchthickness}{#1}},
         hatchshift/.code={\setlength{\hatchshift}{#1}},
         hatchcolor/.code={\renewcommand{\hatchcolor}{#1}}}
\tikzset{hatchspread=3pt,
         hatchthickness=0.4pt,
         hatchshift=0pt,
         hatchcolor=black}
\pgfdeclarepatternformonly[\hatchspread,\hatchthickness,\hatchshift,\hatchcolor]
   {custom north west lines}
   {\pgfqpoint{\dimexpr-2\hatchthickness}{\dimexpr-2\hatchthickness}}
   {\pgfqpoint{\dimexpr\hatchspread+2\hatchthickness}{\dimexpr\hatchspread+2\hatchthickness}}
   {\pgfqpoint{\dimexpr\hatchspread}{\dimexpr\hatchspread}}
   {
    \pgfsetlinewidth{\hatchthickness}
    \pgfpathmoveto{\pgfqpoint{0pt}{\dimexpr\hatchspread+\hatchshift}}
    \pgfpathlineto{\pgfqpoint{\dimexpr\hatchspread+0.15pt+\hatchshift}{-0.15pt}}
    \ifdim \hatchshift > 0pt
      \pgfpathmoveto{\pgfqpoint{0pt}{\hatchshift}}
      \pgfpathlineto{\pgfqpoint{\dimexpr0.15pt+\hatchshift}{-0.15pt}}
    \fi
    \pgfsetstrokecolor{\hatchcolor}
    \pgfusepath{stroke}
   }

   \pgfdeclarepatternformonly[\hatchspread,\hatchthickness,\hatchshift,\hatchcolor]
   {custom north east lines}
   {\pgfqpoint{\dimexpr-2\hatchthickness}{\dimexpr-2\hatchthickness}}
   {\pgfqpoint{\dimexpr\hatchspread+2\hatchthickness}{\dimexpr\hatchspread+2\hatchthickness}}
   {\pgfqpoint{\dimexpr\hatchspread}{\dimexpr\hatchspread}}
   {
    \pgfsetlinewidth{\hatchthickness}
    \pgfpathmoveto{\pgfqpoint{\dimexpr\hatchshift-0.15pt}{-0.15pt}}
    \pgfpathlineto{\pgfqpoint{\dimexpr\hatchspread+0.15pt}{\dimexpr\hatchspread-\hatchshift+0.15pt}}
    \ifdim \hatchshift > 0pt
      \pgfpathmoveto{\pgfqpoint{-0.15pt}{\dimexpr\hatchspread-\hatchshift-0.15pt}}
      \pgfpathlineto{\pgfqpoint{\dimexpr\hatchshift+0.15pt}{\dimexpr\hatchspread+0.15pt}}
    \fi
    \pgfsetstrokecolor{\hatchcolor}
    \pgfusepath{stroke}
   }

\usepackage{amsmath,amssymb,amsfonts,dsfont}
\usepackage{mathrsfs}
\usepackage{enumerate}
\usepackage{physics}
\usepackage{ytableau}
\ytableausetup{boxsize=1.1em,centertableaux}
\usepackage{stmaryrd}
\usepackage{nicefrac}
\allowdisplaybreaks[1]
\usepackage{cases}
\usepackage{bm}
\usepackage{bbm}

\usepackage{multirow}
\usepackage{booktabs}
\usepackage{pdflscape}
\usepackage{array}
\usepackage{arydshln}
\usepackage{float}

\usepackage[shortlabels]{enumitem}

\newcommand{\cK}{{\cal K}\xspace}
\renewcommand{\d}{\ensuremath{\mathrm{d}}\xspace}

\newcommand{\SL}{\ensuremath{\mathrm{SL}}\xspace}

\newcommand{\vol}{{\,\rm vol}}
\def\sst#1{{\scriptscriptstyle #1}}
\newcommand{\ov}[1]{\overline{#1}}
\newcommand{\U}[1]{{\rm U}(#1)}
\newcommand{\SU}[1]{{\rm SU}(#1)}
\newcommand{\mt}[1]{\begin{equation}\begin{split}#1\end{split}\end{equation}}
\newcommand{\ttr}[1]{\widetilde{\rm Tr}\left (#1\right )}
\newcommand{\vs}{{\rm Vol}_\Sigma}
\newcommand{\del}{\partial}
\newcommand{\nl}{\\[0.5em]}
\newcommand{\lu}{l_{\rm su}}
\newcommand{\ls}{l_{\sigma}}
\newcommand{\lt}{l_{t}}
\newcommand{\ct}{c_{t}}
\newcommand{\cs}{c_{\sigma}}
\newcommand{\cy}{c_{y}}
\newcommand{\cu}{c_{\rm su}}
\newcommand{\dg}{{\rm deg}\,}
\newcommand{\Q}{\texttt{Q}}
\newcommand{\PP}{\texttt{P}}
\newcommand{\jsm}[1]{j_{\sigma\,#1}}
\newcommand{\jtm}[1]{j_{t\,#1}}
\def\0{{\sst{(0)}}}
\def\1{{\sst{(1)}}}
\def\2{{\sst{(2)}}}
\def\3{{\sst{(3)}}}
\def\4{{\sst{(4)}}}
\def\5{{\sst{(5)}}}
\def\6{{\sst{(6)}}}
\def\7{{\sst{(7)}}}
\def\8{{\sst{(8)}}}

\usepackage[subfigure]{tocloft}     
\newcommand{\listnotetitle}{\Large List of Notes}
\newlistof{notes}{nt}{\listnotetitle}

\makeatletter

\@addtoreset{equation}{section}
\makeatother

\begin{document}

\begin{titlepage}

\begin{flushright}

   MI-HET-899 \\
   \today

\end{flushright}

\vspace{25pt}

   \begin{center}
   \baselineskip=16pt

   \begin{Large}

   \mbox{ \bfseries \boldmath  Worldsheet perspective on non-supersymmetric ${\rm AdS}_{3}$ vacua}

   \end{Large}

\vspace{25pt}

{\large  Camille Eloy$^{1}$ \,and\, Michele Galli$^{2,3}$}
      
\vspace{25pt}

   \begin{small}

   {\it $^{1}$ ENS de Lyon, CNRS, LPENSL, UMR5672, 69342, Lyon cedex 07, France}   \\

   \vspace{10pt}
   
   {\it $^{2}$ Mitchell Institute for Fundamental Physics and Astronomy, \\
   Texas A\&M University, College Station, TX, 77843, USA}   \\
    \vspace{10pt}
    
   {\it $^3$ School of Mathematics and Physics, University of Queensland,\\
St Lucia, Brisbane, Queensland 4072, Australia}
      
   \end{small}

\vskip 50pt

\end{center}

\begin{center}
\textbf{Abstract}\\
\end{center}

\begin{quote} 
We construct the worldsheet theory describing strings on a pure NSNS background which corresponds to a particular deformation of AdS$_3\times S^3 \times {\rm T}^4$. The deformation in question was first constructed in the supergravity limit using exceptional field theory techniques. The solution breaks all supersymmetry and is perturbatively stable within type II supergravities. Geometrically, it squashes the $S^3$ and mixes one of the torus direction with the $S^3$ angles. We build the worldsheet theory by coupling two free fields to the ${\rm SU} (2) \times {\rm U} (1)$ Wess-Zumino-Witten model and then gauge a specific null subgroup of the isometries. We show that gauge invariance of the quantum theory on a torus worldsheet discretises the continuous deformation parameter in a way which is otherwise invisible in supergravity, even upon including $\alpha '$-corrections. We then show that the Kaluza-Klein spectrum computed in the literature can be recovered directly on the worldsheet by appropriately imposing the BRST constraints arising from the gauging on the worldsheet. Finally, we use a spectral sequence and the Wakimoto free field realisation of the ${\rm SU} (2)$ Wess-Zumino-Witten model to compute the holomorphic BRST cohomology exactly and provide a closed form expression for all the gauge invariant states in the theory. 
\end{quote}

\vfill

\thispagestyle{empty}

\end{titlepage}

\tableofcontents

\newpage
\allowdisplaybreaks
\section{Introduction} \label{sec: intro}
Holography and string theory provide some of the best understood frameworks to tackle concrete problems in quantum gravity. More specifically, there is a ``holographic dictionary'' \cite{Maldacena:1997re,Henningson:1998gx,deHaro:2000vlm} which relates string theory on an asymptotically AdS$_d$ spacetime to a quantum field theory defined on the $d-1$-dimensional boundary of AdS with conformal symmetry. Crucially this is a strong/weak duality, so one can perform string theory calculations at weak coupling and compute observables in a strongly coupled dual QFT. Because of this, the string theory side is typically studied in its low energy limit: supergravity.

Supergravity is an extremely powerful tool to understand string backgrounds, especially with non-trivial Ramond-Ramond fluxes. Two prototypical examples are the dualities between strings on AdS$_5\times S^5$ being dual to ${\cal N}=4$ SYM \cite{Maldacena:1997re} or type IIA on AdS$_4\times\mathbb C P^3$ being dual to ABJM \cite{Aharony:2008ug}. In both instances, the relevant supergravity backgrounds have non-trivial RR-fluxes turned on. A notable exception is the AdS$_3$/CFT$_2$ duality. In this case, string theory on AdS$_3\times S^3\times {\rm T}^4$ with pure NSNS flux is dual to the symmetric product orbifold CFT ${\rm Sym}^N(T^4)$ \cite{Eberhardt:2018ouy}. Crucially, the duality only holds in the \textit{tensionless} limit of the string, namely when the level of the string worldsheet Wess-Zumino-Witten (WZW) model is set to $k=1$. This regime is in some sense the ``opposite'' of supergravity. This corner of the AdS/CFT correspondence is exceptionally well understood, with exact matching of both the spectrum and a large class of correlation functions between the string and field theory sides \cite{Eberhardt:2018ouy,Eberhardt:2019ywk}. There is significantly less control over the field theory side when one goes away from the tensionless limit, or when non-trivial RR fluxes are turned on.

String theory on AdS$_3\times S^3\times {\rm T}^4$ has received a lot of attention in the literature precisely because it can be understood using extremely diverse methods ranging from supergravity, two-dimensional conformal field theory and integrability \cite{Babichenko:2009dk,Cagnazzo:2012se,Borsato:2014hja,Sfondrini:2014via,Seibold:2024qkh}. The motivation for this paper stems from the supergravity analysis of ref.~\cite{Eloy:2021,Eloy:2023,Eloy:2023acy,Eloy:2024lwn}. The authors use generalised geometry and exceptional field theory techniques \cite{Hohm:2014tva,Hohm:2017,Malek:2019eaz,Malek:2020yue,Eloy:2020uix} to construct and analyse consistent truncations of type II supergravities to three dimensions. They find infinite families of AdS$_3$ vacua in three dimensional (half-)maximal supergravities and uplift the solutions to 10~dimensions, leading to backgrounds with a deformed internal space. The moduli space of AdS$_3$ vacua exhibits three particularly interesting features. 
\begin{enumerate}
    \item The deformation is built on pure NSNS fluxes.

    \item The full Kaluza-Klein spectrum of fluctuations can be computed as a function of the various deformation parameters.  
    \item The moduli space includes regions that break all supersymmetries but remain perturbatively stable. 
    \item Often there appears to be a continuous limit in parameter space (at least in the supergravity limit) connecting supersymmetric and non-supersymmetric solutions. In some cases this limit protects the non-SUSY solutions from certain non-perturbative decay channels \cite{Eloy:2023} such as Witten's bubble of nothing \cite{Witten:1981gj}. 
\end{enumerate}
The properties listed above make these solutions particularly interesting candidates to test the swampland conjecture stating that there cannot exist a stable non-supersymmetric AdS vacuum \cite{Ooguri:2016pdq}.

There are several natural questions that come to mind when thinking about this class of deformations, let us stress two of them.
\begin{enumerate}
    \item Do these solutions survive $\alpha'$ and string loop corrections? 
    \item Can we match these deformations with exactly marginal deformations of the symmetric product orbifold CFT? 
\end{enumerate}
Clearly, neither of these questions can be answered within supergravity. One needs to understand perturbative string theory on these backgrounds. The remainder of this paper constitutes the first step in this direction. We will focus on a particular 1-parameter family of solutions discussed in ref.~\cite{Eloy:2023acy}, which we call $\zeta$-deformation in the following. Its ten-dimensional background is of the form ${\rm AdS}_{3}\times {\rm T}^{3} \times M_{\zeta}^{4}$, with $M_{\zeta}^{4}$ a deformation of $S^{3} \times S^{1}$. We will show that the $\zeta$-deformation corresponds to a specific gauging of the string worldsheet $\SL(2,\mathbb{R})\times \SU 2\times {\rm U}(1)^4$ WZW model and will use BRST techniques to study its spectrum. Our specific goals with respect to points 1. and 2. above are the following.
\begin{enumerate}
    \item We show that the solutions do not get $\alpha'$-corrected at any order. String loop effects are more subtle, and we find that they can discretise the deformation depending on the topology of the gauge group. 
    \item Our construction is a first step towards understanding these deformations on the worldsheet. However we restrict our attention to the sector of the theory which is affected by the deformation, namely $\SU 2\times \U1$, and ignore the remaining fields in the sigma model. In addition we do not look at the tensionless limit, we instead consider arbitrary values of the level $k$. Understanding the tensionless limit requires a detailed analysis of the full string sigma model at level $k=1$ which we leave for future work. The goal of this manuscript is not to attempt a holographic matching. Our goal is to identify the deformation as a particular null gauging which can in principle be implemented \textit{outside} the supergravity limit, as in the free field realisation of the tensionless limit of strings on AdS$_3\times S^3\times {\rm T}^4$, where we do not have explicit expressions for the metric and $B$-field of the backgorund. However, gauging a set of peculiar currents should still be viable in this setting, which makes our analysis a first step to understand these deformations on the dual CFT side.
\end{enumerate}

The sections of the paper are organised as follows. We review in sec.~\ref{sec:sugra} the $\zeta$-deformed supergravity backgrounds of ref.~\cite{Eloy:2023acy} to establish notation and recall the exact solution we will describe using the worldsheet formalism. After reviewing some basic facts about WZW models and their gaugings in sec.~\ref{s:wzwrecap}, we discuss in sec.~\ref{sec:gwzw} the specific example relevant for us: a null gauging of the $\SU 2\times \U1\times \U 1\times \mathbb R ^+$ WZW. We show that the global topology of the gauge group severly restricts the allowed values of the gauging coefficients, in agreement with other examples in the literature \cite{Bufalini:2021ndn,Martinec:2018nco,Chakraborty:2024mls}. We show explicitly in sec.~\ref{sec:sugrarec} that the parameters defining the embedding of the gauge group into $\SU 2 \times \U1 \times \U 1\times\mathbb R ^+$ can be tuned to reproduce the deformation of sec.~\ref{sec:sugra}. Crucially we also observe that the constraints due to gauge invariance which we derive in sec.~\ref{sec:gwzw} discretise the deformation. Upon identifying the supergravity states within the string spectrum and imposing the BRST constraints, we recover the conformal dimensions of supergravity states predicted by the Kaluza-Klein mass spectrum performed in ref.~\cite{Eloy:2023,Eloy:2023acy}. We then use in sec.~\ref{sec:sss} the Wakimoto free field realisation of the $\SU 2$~WZW model to compute the null gauging BRST cohomology exactly. This gives us a complete and closed representation of all the BRST-inequivalent states. We close the paper in sec.~\ref{sec:ccl} we conclusions and future perspectives.

\section{Solutions from supergravity}\label{sec:sugra}
We review in this section the supergravity solutions obtained in ref.~\cite{Eloy:2021,Eloy:2023,Eloy:2023acy,Eloy:2024lwn} and their spectrum.

   \subsection[Round \texorpdfstring{${\rm AdS}_{3}\times S^{3} \times {\rm T}^{4}$}{AdS3xS3xT4}]{Round \texorpdfstring{\boldmath ${\rm AdS}_{3}\times S^{3} \times {\rm T}^{4}$}{AdS3xS3xT4}} \label{sec:sugrasol}
   Let us start with the round ${\rm AdS}_{3}\times S^3\times{\rm T}^4$ solution to set the notations. The background in string frame has the expression
   \begin{equation} \label{eq:roundS3T4}
      \begin{aligned}
         e^{\hat\Phi}&=R^{1/2},\\[5pt]
         \d\hat{s}^2&= \ell_{\rm AdS}^{2}\,\d s^2({\rm AdS}_3)+\ell_{\rm AdS}^{2}\,\Big(\d\theta^2+\cos^2(\theta)\,\d\phi_{1}^2+\sin^2(\theta)\,\d\phi_{2}^2\Big)+R^{2}\,\delta_{ab}\,\d y^{a}\d y^{b},\\[5pt]
         \hat{H}_\3&= 2\ell_{\rm AdS}^{2}\,\vol({\rm AdS}_3)+2\ell_{\rm AdS}^{2}\sin(\theta)\cos(\theta)\,\d\theta\wedge\d\phi_{1}\wedge\d\phi_{2},     \\[5pt]
         \hat{G}_\1&=\hat{G}_\3=\hat{G}_\5=0,
      \end{aligned}
   \end{equation}
   with $a,b\in\llbracket4,7\rrbracket$. We will not need the explicit expression of the ${\rm AdS}_{3}$ part in the following, and we denote the AdS length by~$\ell_{\rm AdS}$. The coordinates $\theta,\phi_{1}$ and $\phi_{2}$ parametrise the round sphere $S^{3}$, and $y^{a}$ the torus $T^{4}$ of radii $R$. This background can be described using string theory only if the radius of $S^{3}$ is equal to the AdS length. The coordinates' ranges are
   \begin{equation}  \label{eq: anglerangesS3T4}
      0\leq\theta\leq\frac\pi2,   \qquad
      0\leq\phi_{1},\phi_{2}\leq 2\pi,  \qquad
      0\leq y^a\leq 2\pi\,R_{y},
   \end{equation}
   \textit{i.e.} the $S^{3}$ angles $\phi_{1}$ and $\phi_{2}$ are $2\pi$ periodic, whereas the ${\rm T}^{4}$ coordinates $y^{a}$ are $2\pi\,R_{y}$ periodic. The local internal two-form potential has the expression
   \begin{align}  \label{eq: BroundS3T4}
      \hat{B}_\2&= \ell_{\rm AdS}^{2}\sin^2(\theta)\,\d\phi_{1}\wedge\d\phi_{2}.
   \end{align}

   The solution~\eqref{eq:roundS3T4} preserves ${\cal N}=(4,4)$ supersymmetries and its superisometries are given by the supergroup
   \begin{equation}
      \mathcal{G}=\Big[\widetilde{{\rm SU}(2)}_{\rm L}\ltimes {\rm SU}(2\vert1,1)_{\rm L}\Big]\times\Big[\widetilde{{\rm SU}(2)}_{\rm R}\ltimes {\rm SU}(2\vert1,1)_{\rm R}\Big]\times{\rm U}(1)^{4},
   \end{equation}
   with $\text{SU}(2\vert1,1)$ the small $\mathcal{N}=4$ supergroup in three dimensions. The even part
   \begin{equation} \label{eq:backgroundisoT4}
      {\rm SO}(2,2)\times{\rm SO}(4)\times{\rm U}(1)^4
   \end{equation}
   of ${\cal G}$ corresponds to the isometries of AdS$_3\times S^3\times{\rm T}^4$, with ${\rm SO}(2,2)\simeq{\rm SL}(2,\mathbb{R})_{\rm L}\times{\rm SL}(2,\mathbb{R})_{\rm R}$ and ${\rm SO}(4)\simeq{\rm SU}(2)_{\rm L}\times{\rm SU}(2)_{\rm R}$. The extra global factor $\widetilde{{\rm SO}(4)}\simeq\widetilde{{\rm SU}(2)}_{\rm L}\times\widetilde{{\rm SU}(2)}_{\rm R}$ corresponds to the freedom to reshuffle the labels of the $T^{4}$ angles. The long multiplets of $\text{SU}(2)_-\ltimes \text{SU}(2\vert1,1)_+$ are denoted $\left[\Delta,j^{+},j^{-}\right]$ (see ref.~\cite{Eloy:2021,Eloy:2024lwn} for the notations) and the ${\rm U}(1)^4$ charges are denoted by  $p_{a}$. The spectrum of type II supergravity around the round background is then~\cite{deBoer:1998kjm}
   \begin{equation} \label{eq:spectrumSU211_S3T4}
      \mathcal{S}=\bigoplus_{\substack{j\geq0\\p_{a}\in\mathbb{Z}^4}}\Big(\big[h_{0},j,0\big]\otimes\big[h_{0},j,0\big]\Big)_{p_{4},p_{5},p_{6},p_{7}},
   \end{equation}
   where
   \begin{equation} \label{eq:confdimoriginT4}
      h_0=-\frac{1}{2}+\frac{1}{2}\sqrt{1+4\,j\big(j+1\big)+\sum_{a=4}^{7} \bigg(\frac{\ell_{\rm AdS}}{RR_{y}}\,p_{a}\bigg)^{2}},
   \end{equation}
   with half-integers $j$ labelling ${\rm SU}(2)$ spins.

   \subsection[\texorpdfstring{$\zeta$}{zeta} deformation]{\texorpdfstring{\boldmath $\zeta$}{zeta} deformation} \label{sec:zetadef}
   We now turn to the $\zeta$-deformed background generated in ref.~\cite{Eloy:2021,Eloy:2023acy} using techniques from exceptional field theory. The explicit solution in string frame is\footnote{We add here the AdS length $\ell_{\rm AdS}$ and the torus radius $R$ to the solution. In the notations of the eq.~(38) of ref.~\cite{Eloy:2023acy}, the ${\rm E}_{8(8)}/{\rm SO}(16)$ coset representative generating the deformation is $\mathcal{V}_{\cal\ov M}{}^{\cal\ov N}=
      {\rm exp}\Big[-R\,\zeta\,f^{\ov 3 \ov 7}+\frac{\zeta}{R}\,f^{\ov 3}{}_{\ov 7}\Big].$}
   \begin{equation}  \label{eq:zetaparamin10D}
      \begin{aligned}
         e^{\hat\Phi}&=R^{1/2}\sqrt{\Delta},\\[5pt]
         \d\hat{s}^2&= \ell_{\rm AdS}^{2}\,\d s^2({\rm AdS}_3) + R^{2}\,\d s^2({\rm T}^3) + \ell_{\rm AdS}^{2}\,\d\theta^2\\
         &\quad + \Delta\,\bigg[\cos^2(\theta)\,\Big(\ell_{\rm AdS}\,\d\phi_{1}+R\,\zeta\,\d y^7\Big)^{2}+\sin^2(\theta)\,\Big(-\ell_{\rm AdS}\,\zeta\,\d\phi_{2}+R\,\d y^7\Big)^{2}\\
         &\qquad\qquad+\ell_{\rm AdS}^{2}\,\sin^2(\theta)\,\d\phi_{2}^2+R^{2}\cos^2(\theta)\,(\d y^{7})^{2}\bigg],\\[5pt]
         \hat{H}_\3&= 2\ell_{\rm AdS}^{2}\vol({\rm AdS}_3)+\sin(2\theta)\,\Delta^2\d\theta\wedge\Big(\ell_{\rm AdS}\,\d\phi_{1}+R\,\zeta\,\d y^7\Big)\wedge\Big(\ell_{\rm AdS}\,\big(1+\zeta^2\big)\,\d\phi_{2}-R\,\zeta\,\d y^7\Big),     \\[5pt]
         \hat{G}_\1&=\hat{G}_\3=\hat{G}_\5=0,
      \end{aligned}
   \end{equation}
   with
   \begin{equation}
      \Delta=\frac{1}{1+\zeta^2\cos^2(\theta)}.
   \end{equation}
   The internal two-form can be written as
   \begin{equation}
      \hat{B}_\2 = \Delta\Big(\ell_{\rm AdS}^{2}\,\sin^{2}(\theta)\,\d\phi_{1}\wedge\d\phi_{2} + R\ell_{\rm AdS}\,\zeta\,\cos^{2}(\theta)\,\d\phi_{1}\wedge\d y^{7} - R\ell_{\rm AdS}\,\zeta\,\sin^{2}(\theta)\,\d\phi_{2}\wedge\d y^{7}\Big).
   \end{equation}

   The deformation leaves the ${\rm AdS}_{3}$ factor and $T^{3}$ unchanged, but it mixes non trivially the $S^{3}$ sphere with one ${\rm U}(1)$ direction of the torus, that we parametrize with the coordinate $y^{7}$. It generically breaks the ${\rm SO}(4)$ factor in eq~\eqref{eq:backgroundisoT4} to its Cartan subalgebra ${\rm U}(1)_{\rm L}\times{\rm U}(1)_{\rm R}$ and all supersymmetries. Its Kaluza-Klein spectrum can nevertheless be computed explicitly thanks to the spectroscopy techniques of exceptional field theory~\cite{Malek:2019eaz,Malek:2020yue,Eloy:2020uix}. The explicit spectrum can be obtained from the round one of eq.~\eqref{eq:spectrumSU211_S3T4} by shifting the dimensions~\eqref{eq:confdimoriginT4} of each physical mode as~\cite{Eloy:2023acy}
   \begin{equation}  \label{eq:spectrumshiftzeta}
      \left(\frac{\ell_{\rm AdS}}{RR_{y}}\,p_{7}\right)^{2} \longrightarrow \left(\frac{\ell_{\rm AdS}}{RR_{y}}\,p_{7}\right)^{2} + \bigg(m+\ov{m}+(m-\ov{m})\,\left(1+\zeta^{2}\right)-\zeta\,\frac{\ell_{\rm AdS}}{RR_{y}}\,p_{7}\bigg)^{2}-4\,m^{2},
   \end{equation}
   for $m$ and $\ov{m}$ the half-integer-normalised charges of the ${\rm U}(1)_{\rm L}\times{\rm U}(1)_{\rm R}$ Cartan subalgebra of the ${\rm SO}(4)$ isometries of $S^{3}$. Explicitly, $m,\ov{m}\in\{-j,-j+1,\ldots,j-1,j\}$ for a ${\rm SU}(2)$ spin $j$.

\section{Review of the \texorpdfstring{${\rm SL}(2,\mathbb{R}) \times \SU 2\times {\rm U}(1)^4$}{SL(2)SU(2)U(1)4} Wess-Zumino-Witten model} \label{s:wzwrecap}

Our goal is to study features of perturbative string theory on the background \eqref{eq:zetaparamin10D} we discussed in sec.~\ref{sec:sugra}. Since these are pure NSNS solutions, one can do this by appropriately deforming a Wess-Zumino-Witten model with target $\SL(2,\mathbb{R})\times \SU 2\times {\rm U}(1)^4$. We start by reviewing the aspects of this WZW model needed for our discussion. The literature on this subject is vast \cite{Zamolodchikov:1986bd,Kutasov:1998zh,Giveon:1998ns,Maldacena:2000hw,Maldacena:2000kv,Maldacena:2001km,Pakman:2003cu,Eberhardt:2018ouy,Eberhardt:2019ywk} and we will make no attempt to provide an exhaustive review. We point the reader to ref.~\cite{Kovensky:2026usc} for a comprehensive resource to study the subject.

    \subsection{Wess-Zumino-Witten models}
    WZW models are conformal field theories defined on a two dimensional manifold\footnote{We restrict our discussion to manifolds without boundary.} $\Sigma$ by the action
    \mt {\frac{k}{2\pi}\int_\Sigma {\rm Tr}\big(\del _z g^{-1}\del_{\ov z} g\big)\ {\rm Vol}_\Sigma +\frac{ik}{12\pi}\int _B {\rm Tr}\big[(g^{-1}\, \d g)\wedge(g^{-1}\, \d g)\wedge(g^{-1}\, \d g)\big],\label{eq:undefacn}}
    where $B$ is chosen such that $\del B= \Sigma$. We denote the worldsheet coordinates by $x_{1,2}$ and use the complex coordinates 
    \mt {z= x_1 + i\,x_2.}
    We define the volume form on $\Sigma$ as
    \mt {\vs = {\rm d}x_1 \wedge {\rm d}x_2 = \frac{i}{2}\,{\rm d}z \wedge {\rm d}\ov z.}
    In the following we will restrict to the cases where  $\Sigma$ is either the infinite cylinder or the square torus. We pick $x_2$ to be $2\pi$ periodic,
    \mt {x_2\sim x_2 + 2\pi \quad {\rm and} \quad z + 2i\pi \sim z,\quad \ov z - 2i\pi \sim \ov z. \label{eq:WSperiod}}    
    In eq.~\eqref{eq:undefacn}, the fundamental field $g$ is a map $g:\Sigma \rightarrow G$ from the worldsheet $\Sigma$ into a Lie group $G$, and $k$ is called the ``level'' of the model.

    The equations of motion following from the action~\eqref{eq:undefacn} are
    \mt {\del_{\ov z}(\del_z g g^{-1})=0,}
    or equivalently upon conjugation by $g$ 
    \mt {\del _z(g^{-1}\del _{\ov z}g)=0.}
    They define holomorphic and anti-holomorphic currents
    \begin{equation} \label{eq:WZWcurrents}
        j = -k\,\del_z gg^{-1} \quad \ov j = k\,g^{-1}\del _{\ov z}g.
    \end{equation}
    Quantisation of the theory largely relies on the Kac-Moody symmetry generated by $j$ and $\ov j$. We will now briefly review some general facts, mostly to establish notation. We will restrict to the holomorphic sector as is typically done, with the anti-holomorphic being analogous. The currents obey the following operator product expansions (OPE):
    \mt {j^a(z)j^b(w)= \frac {k\,\kappa ^{ab}}{(z-w)^2}+ i\,\frac {f^{ab}{}_c\, j^c(w)}{z-w}+\ldots \, ,\label{eq:stdcurr}}
    where $\kappa ^{ab}$ is the Killing form on the Lie algebra of $G$, which we denote by $\mathfrak g$. As usual in conformal field theory we will also be interested in expanding fields on the punctured plane. We denote the complex coordinate on the plane by $u$ with the standard parametrisation 
    \mt {u = e^{z},}
    which defines a diffeomorphism $\mathbb R \times S^1\cong \mathbb R^2 \setminus \{0\}$. Note that we will denote derivatives along $u$ by the standard notation $\del_u=\del$ and $\del _{\ov u}= \ov \del$.  The current $j$ is a weight $(1,0)$ primary and as such it admits the following expansion on the plane:
    \mt {j = \sum _{n\in \mathbb Z}u^{-n-1}j_n,
    \label{eq:currentexpansion}}
    where $j_n$ are its modes. The OPE \eqref{eq:stdcurr} implies the following commutation relations among the modes of~$j$:
    \mt{[j^a{}_m,j^b{}_n]= mk\,\kappa ^ {ab}\, \delta_{m+n,0}+ i\,f^{ab}{}_c\, j^c {}_{m+n},}
    where $\kappa ^{ab}$ is the Killing form on $\mathfrak g$.

    \subsection[\texorpdfstring{${\rm SL}(2,\mathbb{R})\times {\rm SU}(2)\times {\rm U}(1)^4$}{SL2xSU2xU14} WZW model]{\texorpdfstring{\boldmath ${\rm SL}(2,\mathbb{R})\times {\rm SU}(2)\times {\rm U}(1)^4$}{SL2xSU2xU14} WZW model} \label{sec:SL2SU2U14WZW}
    In the following, we will focus on the $\mathcal{N}=1$ superconformal WZW model with group manifold
    \begin{equation}  \label{eq:wzwgroup}
      G = {\rm SL}(2,\mathbb{R})\times {\rm SU}(2)\times {\rm U}(1)^{4}.
    \end{equation}
    $G$ is then a product of groups. We will discuss the bosonic part of the model only. In order to define a level for each factor in $G$, we will not consider the action~\eqref{eq:undefacn} but rather
    \begin{equation} \label{eq:undefacn2}
        I[g]= \frac{1}{2\pi}\int_\Sigma \ttr{\del _z g^{-1}\del_{\ov z} g} {\rm Vol}_\Sigma +\frac{i}{12\pi}\int _B \ttr{(g^{-1}\, \d g)\wedge(g^{-1}\, \d g)\wedge(g^{-1}\, \d g)},
    \end{equation}
    where the levels are absorbed into the definition of the trace $\ttr{-}$. More specifically, we adopt the convention
    \mt{\ttr{M}=
        {\rm Tr}\left[
        \begin{pmatrix}
            k\,\mathds{1}_{\rm sl}& & \\
             & k\,\mathds{1}_{\rm su} & \\
             & & k_{y}R_{y}^{2}
        \end{pmatrix}
        \, M \right],
        }
    where ${\rm Tr}(-)$ denotes the usual trace and where $M \in G$ is block diagonal in each factor. The levels of the ${\rm SL}(2,\mathbb{R})$ and ${\rm SU}(2)$ factors match, as required for the model to be superconformal, and are denoted by $k$. In the $\SU 2$ case, this number has to be an integer to ensure that the quantum theory does not depend on the extension of the map $g$ to the 3-manifold $B$. The level of the ${\rm U}(1)^{4}$ factor is denoted by $k_{y}$, and $R_{y}$ is the periodicity of the free boson, as we explain below.

    In the following, the deformations we will study only affect a $\SU 2 \times {\rm U}(1)$ factor, hence most of our discussion will restrict to this sector of the theory. In particular, we will not detail how the ${\rm SL}(2,\mathbb{R})$ part of the action is parametrised. The fundamental field $g\in {\rm SL}(2,\mathbb{R})\times {\rm SU}(2)\times {\rm U}(1)^{4}$ is parametrized as the block-diagonal matrix
    \begin{equation} \label{eq:gSL2SU2U1}
        g =
        \begin{pmatrix}
            g_{\rm sl} & & \\
             & g_{\rm su} & \\
             & & g_{y}
        \end{pmatrix},
    \end{equation}
    with
    \begin{equation} \label{eq:groupelements}
      \begin{aligned}
         g_{\rm su} &= e^{i(\phi_1+\phi_2)\sigma_3/2}e^{i\theta\sigma_1}e^{i(\phi_1-\phi_2)\sigma_3/2},\\
         g_{y} &= e^{i\big(y^{4}+y^{5}+y^{6}+y^{7}\big)/R_{y}},
      \end{aligned}
    \end{equation}
    and $\sigma_i$ the Pauli matrices. The sphere angles $\phi_{1,2}$ are $2\pi$-periodic, whereas the torii angles $y^{a}$ are $2\pi R_{y}$-periodic. All coordinates are understood as fields on the worldsheet depending on the coordinates $z, \ov{z}$. The periodicity properties~\eqref{eq:WSperiod} then translate to:
    \begin{equation}
      \phi_{i}(z+2i\pi,\ov z-2i\pi) = \phi_{i}(z,\ov z) + 2\pi w_{\phi_i}, \quad y^{a}(z+2i\pi,\ov z-2i\pi) = y^{a}(z,\ov z) + 2\pi\,R_{y}w_{y^a},     
    \end{equation}
   where $w_{\phi_i}$ and $w_{y^a}$ are integers. The full action is
   \begin{equation} \label{eq:WZWT4}
      \begin{aligned}
         I[g] &= I_{{\rm SL}(2,\mathbb{R})} + \frac{k_{y}}{2\pi}\int_{\Sigma}\vs\ \delta_{ab}\,\partial_{z} y^a\partial_{\ov z} y^b \\
         &\quad+ \frac{k}{\pi}\int_\Sigma\vs\ \Big(\partial_{z}\theta\partial_{\ov z}\theta+\cos^2(\theta)\,\partial_{z}\phi_1\partial_{\ov z}\phi_1+\sin^2(\theta)\,\partial_{z}\phi_2\partial_{\ov z}\phi_2 +\sin^2(\theta)\,\big(\partial_{z}\phi_1\partial_{\ov z}\phi_2-\partial_{z}\phi_2\partial_{\ov z}\phi_1\big)\Big).
      \end{aligned}
   \end{equation}
    To make contact with the supergravity solution~\eqref{eq:roundS3T4}, we have to compare the action~\eqref{eq:WZWT4} with the sigma model action we would get by substituting \eqref{eq:roundS3T4} into the generic expression
    \begin{equation} \label{eq:gensigma}
      \frac{1}{\pi}\int_\Sigma\ \partial_{z} y^{i}\partial_{\ov z} y^{j}\,E_{ij}\,\vs,
    \end{equation}
    with generic coordinates $y^{i}$ and $E_{ij}=(\d\hat{s}^2)_{ij}+\hat{B}_{ij}$. This fixes the levels to
    \begin{equation} \label{eq:levelroundback}
      k = \ell_{\rm AdS}^{2}, \qquad k_{y} = 2R^{2}.
    \end{equation}

    \subsection{Spectrum} \label{sec:undefspec}
    We end this compact review with some information on the spectrum of states of the model. The Hilbert space of the quantum theory is constructed from irreducible representations of the two commuting copies of Kac-Moody algebras generated by the currents $j$ and $\ov j$ of eq.~\eqref{eq:WZWcurrents}. We will now briefly review the $\SL(2,\mathbb{R})$, $\SU 2$ and ${\rm U}(1)$ cases, focusing on the holomorphic sector.
    
    \paragraph{\boldmath $\SU 2$}
    The quantum theory of the $\SU 2$ WZW model is built out of representations of the Kac-Moody algebra $\widehat {\mathfrak{su}}(2)_k$~\cite{Gepner:1986wi,Witten:1983ar}. We define the currents as
    \begin{equation} \label{eq:currentsSU}
        \begin{aligned}
            j^{3}_{\rm su} &= ik\,\Big(\cos^{2}(\theta)\,\partial\phi_{1}+\sin^{2}(\theta)\,\partial\phi_{2}\Big), \qquad j_{\rm su}^{\pm} = ik\,\bigg(\partial\theta \pm\frac{i}{2}\,\sin(2\theta)\,\big(\partial\phi_{1}-\partial\phi_{2}\big)\bigg)e^{\mp i(\phi_{1}+\phi_{2})},\\
            \ov j^{3}_{\rm su} &= ik\,\Big(-\cos^{2}(\theta)\,\ov\partial\phi_{1}+\sin^{2}(\theta)\,\ov\partial\phi_{2}\Big), \qquad \ov{j}_{\rm su}^{\pm} = -ik\,\bigg(\ov\partial\theta \mp \frac{i}{2}\,\sin(2\theta)\,\big(\ov\partial\phi_{1}+\ov\partial\phi_{2}\big)\bigg)e^{\pm i(\phi_{1}-\phi_{2})},
        \end{aligned}
    \end{equation}
    whose modes, in the sense of eq.~\eqref{eq:currentexpansion}, satisfy the following commutation relations:
    \begin{equation}
     \begin{split}
        [j^3_{{\rm su}\,m},\, j^3_{{\rm su}\,n}]&=m\,\frac{k}{2}\,\delta_{m+n,0},\quad [j^3_{{\rm su}\,m},j^\pm_{{\rm su}\,n}]=\pm j^\pm_{{\rm su}\,m+n}, \quad [j^+_{{\rm su}\,m},\, j^-_{{\rm su}\,n}]=2\,j^3_{{\rm su}\,m+n}+k\,m\,\delta_{m+n,0}, \label{eq:su2comm}
     \end{split}
    \end{equation}
    and similarly for $\ov{j}^{i}_{\rm su}$. The affine primaries $\ket {j,m}$ of the theory are labelled by the half-integer spin $j$ of the representation and quantum numbers $m \in\{-j,-j+1, \ldots ,j-1,j\}$ and satisfy
    \begin{equation} \label{eq:su2prim}
        \begin{gathered}
            j^i_{{\rm su}\,n>0}\ket {j,m}=0, \quad j^3_{{\rm su}\,0}\ket {j,m}=m \ket {j,m}, \quad :j^i_{{\rm su}}j^i_{{\rm su}}:_0\ket {j,m}= j(j+1)\ket {j,m},
        \end{gathered}
     \end{equation} 
    where $:-:$ denotes normal ordering of operators. We have the highest and lowest weight states satisfying
    \mt {j^+_{{\rm su}\,0}\ket {j,j}=j^-_{{\rm su}\,0}\ket {j,-j}=0. }
    Unitarity of the representations also imposes 
    \mt{0\leq j \leq \frac {k}2. }
    The affine descendants are built by acting on the affine primaries $\ket {j,m}$ with negative frequency modes of the current~$j^{i}_{{\rm su}}$. The definitions are analogous in the antiholomorphic sector and in the following we will use $\ov{m}$ to denote the eigenvalues of $\ov{j}^3_{{\rm su}\,0}$.

    Note that it is sometimes convenient to consider the action of ``spectral flow'', which is an automorphism of the $\widehat {\mathfrak {su}}(2)_k$ algebra which maps 
    \mt {
    j^3_{{\rm su}\,0}\longmapsto \widehat j^3_{{\rm su}\,n} = j^3_{{\rm su}\,n} + \frac {k}2\,w\,\delta _{n,0}, \qquad j^{\pm}_{{\rm su}\,n}\longmapsto \widehat j^{\pm}_{{\rm su}\,n} = j^{\pm}_{{\rm su}\,n\pm w},\label{eq:su2spec}
    }
    where $w$ is an integer. The flowed currents in eq.~\eqref{eq:su2spec} satisfy the commutation relations~\eqref{eq:su2comm}, hence one can equivalently build the Hilbert space in terms of flowed primaries $\ket {j,m,w}$, which obey exactly the same conditions~\eqref{eq:su2prim} but involving the hatted currents. Again, the descendants can be constructed by acting with negative frequency modes of $\widehat j^{i}_{\rm su}$. It is important to realise that for $\widehat {\mathfrak{su}}(2)_{k}$ the spectral flow automorphism maps the spectrum into itself, but crucially maps primaries into descendants. However, it does not give rise to new representations. This is not the case for $\widehat {\mathfrak{sl}}(2,\mathbb{R})_{k}$.

    \paragraph{\boldmath $\SL(2,\mathbb{R})$}
    The $\SL(2,\mathbb{R})$ sector of the theory will not be too important in our analysis because it is unaffected by the deformation. We will only need some basic facts about the spectrum of the theory and the current algebra. It is conventional to choose the basis of currents $j^i_{\rm sl}  = (j^3_{\rm sl},j^+_{\rm sl},j^-_{\rm sl})$ which satisfy 
    \mt {
    [j^3_{{\rm sl}\,m},j^3_{{\rm sl}\,n}]= -\frac {k}2\,m& \delta _{m+n,0},\quad  [j^3_{{\rm sl}\,m}, j^\pm_{{\rm sl}\,n}]= \pm  j^\pm_{{\rm sl}\,m+n}, \nl 
    [j^+_{{\rm sl}\,m},j^-_{{\rm sl}\,n}]&=-2 j^3_{{\rm sl}\,m+n} + km\,\delta _{m+n,0}. \label{eq:sl2comm}
    }
    The spectrum is organised into three classes of representations \cite{Maldacena:2000hw}.
    \begin{enumerate}
        \item Lowest weight discrete: ${\cal D}^+_h$. These are states of the form $\ket {h,m'}$ with $m'= h,h+1,h+2,\ldots $ and $j^-_{{\rm sl}\,0}\ket{h,h}=0$. In addition $\frac 12<h<\frac {k-1}2$ where $h$ is a real number. 
        \item Highest weight discrete: ${\cal D}^-_h$. The states are $\ket {h,m'}$ with $m'= -h,-h-1,-h-2,\ldots $ and $j^+_{{\rm sl}\,0}\ket{h,-h}=0$, and again $\frac 12<h<\frac {k-1}2$. 
        \item Principal continuous ${\cal C}^\alpha _h$ with $h= \frac 12 +is$ where $s$ is any non-negative real number and $\alpha$ can be taken without loss to lie in the interval $0\leq\alpha<1$. For this class of states $\ket{h,m'}$ we have $m'= \alpha +q$ for any $q\in \mathbb Z$. 
    \end{enumerate}
    In all cases,
    \begin{equation} \label{eq:sl2prim}
        \begin{gathered}
            j^i_{{\rm sl}\,n>0}\ket {h,m'}=0, \quad j^3_{{\rm sl}\,0}\ket {h,m'}=m' \ket {h,m'}, \quad :j^i_{{\rm sl}}j^i_{{\rm sl}}:_0\ket {h,m'}= -h(h-1)\ket {h,m'}.
        \end{gathered}
     \end{equation} 
    The affine descendants are built by acting on the affine primaries with negative mode oscillators of $j^{i}_{\rm sl}$. The antiholomorphic sector is built in a similar way.
    
    The spectrum also includes so called ``flowed'' representations. These will not be of particular importance to us, so we will only touch upon them. One can consider the following automorphism of the $\widehat{\mathfrak {sl}}(2)_k$ algebra 
    \mt {j^3_{{\rm sl}\,n} \longmapsto \widehat j^3_{{\rm sl}\,n} = j^3_{{\rm sl}\,n} -\frac{k}2\,w'\, \delta _{n,0}, \quad j^\pm_{{\rm sl}\,n}\longmapsto \widehat j^\pm_{{\rm sl}\,n}= j^\pm _{{\rm sl}\,n\pm w'}. \label{eq:sl2flow}
    }
    The hatted currents satisfy the commutation relations~\eqref{eq:sl2comm}. The representations are built in the same way as the unflowed sector, but replacing the standard current modes with their flowed analogues. Namely, the flowed representations are built of states satisfying 
    \mt {\widehat j^i_{{\rm sl}\,n>0}\ket {h,m',w'}=0, \quad \widehat j^3_{{\rm sl}\,0} \ket {h,m',w'}=m'\ket {h,m',w'}.}
    Accordingly, the descendants are built by acting with negative frequency modes of the \textit{hatted} currents. While spectral flow in $\SU 2$ maps the spectrum into itself, in the case of $\SL (2,\mathbb{R})$ it generates genuinely new representations. We point the interested reader to the foundational papers~\cite{Maldacena:2000hw,Maldacena:2000kv,Maldacena:2001km} for a complete treatment.
    
    \paragraph{\boldmath ${\rm U}(1)^{4}$} The ${\rm U}(1)^{4}$ sector corresponds to a collection of four free compact bosons with level $k_{y}$ and periodicity $R_{y}$. The currents are
    \begin{equation} \label{eq:currentsy}
        j_{y^{a}} = ik_{y}\,\partial y^{a}, \quad \ov j_{y^{a}} = ik_{y}\,\ov\partial y^{a}.
    \end{equation}
    Highest weight states $\ket{p_{a},w_{a}}$ are labelled by two integers $p_{a},w_{a}\in\mathbb{Z}$. $p_{a}$ gives the quantized momentum and $w_{a}$ is the winding number. The state $\ket{p_{a},w_{a}}$ is defined by
    \begin{equation} \label{eq:eigenvaluesy}
        \begin{gathered}
            j_{y^{a}\,n>0} \ket{p_{a},w_{a}} =  \ov j_{y^{a}\,n>0} \ket{p_{a},w_{a}} = 0,\\
            j_{y^{a}\,0}\ket{p_{a},w_{a}} = P_{y^{a}}\ket{p_{a},w_{a}},  \quad \ov j_{y^{a}\,0}\ket{p_{a},w_{a}} = \ov{P}_{y^{a}}\ket{p_{a},w_{a}},
        \end{gathered}
    \end{equation}
    where we have introduced
    \begin{equation}
        P_{y^{a}} = \frac{p_{a}}{R_{y}} + \frac{w_{a} k_{y}R_{y}}{2} \quad {\rm and} \quad \ov{P}_{y^{a}} = \frac{p_{a}}{R_{y}} - \frac{w_{a} k_{y}R_{y}}{2}.
    \end{equation}

    \paragraph{\boldmath ${\rm SL}(2,\mathbb{R})\times {\rm SU}(2)\times {\rm U}(1)^4$} Finally, physical states $\ket{\rm phys}$ of the NS sector of the full ${\rm SL}(2,\mathbb{R})\times {\rm SU}(2)\times {\rm U}(1)^4$ model are defined by the Virasoro conditions
    \begin{equation} \label{eq:virasorocond}
        \begin{gathered}
            L_{n>0}\ket{\rm phys} = \ov{L}_{n>0}\ket{\rm phys} = 0,\\
            L_{0}\ket{\rm phys} =  \frac{1}{2}\ket{\rm phys}, \quad \ov{L}_{0}\ket{\rm phys} = \frac{1}{2}\ket{\rm phys},
        \end{gathered}
    \end{equation}
    in terms of the modes of the energy momentum tensor. For an unflowed physical state of quantum numbers $h,j,p_{a},w_{a}$, the Virasoro condition~\eqref{eq:virasorocond} takes the form
    \begin{equation} \label{eq:VirasoroConstraints}
        \begin{aligned}
            -\,\frac{h(h-1)}{k-2} + \frac{j(j+1)}{k+2} + \frac{1}{2k_{y}}\,\sum_{a=4}^{7} P_{y^{a}}^{2} + N &= \frac{1}{2}, \\
            -\,\frac{h(h-1)}{k-2}+ \frac{j(j+1)}{k+2} + \frac{1}{2k_{y}}\,\sum_{a=4}^{7} \ov{P}_{y^{a}}^{2} + \ov{N} &= \frac{1}{2},
        \end{aligned}
    \end{equation}
    where $N$ and $\ov{N}$ are the number of excitations of the state.

    Let us now briefly comment on how to find the supergravity spectrum of sec.~\eqref{sec:sugrasol} in the one of the WZW model. Supergravity states correspond to unflowed states without winding ($w_{a} = 0$), excitation numbers $N=\ov N = 1/2$ and high level $k\gg2$, for which the Virasoro constraints~\eqref{eq:VirasoroConstraints} become
   \begin{equation} \label{eq:VirasoroConstraints2}
      \begin{aligned}
         -\frac{h(h-1)}{k} + \frac{j(j+1)}{k} + \frac{1}{2k_{y}R_{y}^{2}}\sum_{a=4}^{7} p_{a}^{2} = 0,
      \end{aligned}
   \end{equation}
   which, using eq.~\eqref{eq:levelroundback}, reproduces the supergravity computation~\eqref{eq:confdimoriginT4}.
   
\section{Deformation from null-gauged Wess-Zumino-Witten models} \label{sec:gwzw}
The deformation we will consider corresponds to a squashing of the $S^3$ and a non-trivial mixing of the sphere coordinates with one of the $\U 1$ directions. In particular, it does not affect the $\SL (2,\mathbb{R})$ factor of the sigma model, nor does it involve any of the remaining three circles making up $T^4$. We will therefore later specialise to the $\SU 2 \times \U 1$ sector.

    \subsection{Null-gauged Wess-Zumino-Witten models}\label{sec:NG}
    To begin, let us recall some basic facts about null-gauged WZW models \cite{Klimcik:1994wp, Chung:1992mj, Klimcik:1994up}. We will be interested in gauging left and right acting abelian subgroups $G_{\rm L, R}$ of the target space isometries, whose action on the group valued physical field corresponds to 
    \mt {
    g \longmapsto u^{-1}gw,
    \label{eq:gvar}}
    where $u\in G_{\rm L}$ and $w\in G_{\rm R}$ belong to different groups. In general, upon introducing appropriate gauge fields, such a gauge symmetry will be anomalous \cite{Zumino:1983rz}. However, this is not the case when the subgroups $G_{\rm L}$ and $G_{\rm R}$ being gauged are ``null'', namely when
    \mt { \label{eq:NGnullcond}
    \ttr {\xi_{\rm L} ^2}=\ttr {\xi_{\rm R}^2}=0
    }
    for all elements $\xi_{\rm L}\in {\rm Lie}(G_{\rm L})$ and $\xi _{\rm R}\in {\rm Lie}(G_{\rm R})$, and we are using $\ttr{-}$ to denote the ${\rm Ad}$-invariant inner product on the target. For the moment, let us keep the target a generic group $G$. The action we will be working with is 
    \mt {
    S[g,A^{\rm L}, A^{\rm R}]= I[g]+\frac 1{\pi}\int _\Sigma\ttr{A^{\rm R}_{\ov z}g^{-1}\del _{ z}g-A^{\rm L}_{ z }\del _{\ov z} g g^{-1}+A^{\rm R}_{\ov z}g^{-1}A^{\rm L}_{ z}g}\vs,\label{eq:gagngen}
    }
    where $I[g]$ is the usual WZW model action~\eqref{eq:undefacn2} and $A^{\rm L,R}_{z,\ov z}$ are the gauge fields associated to the left and right acting gauge groups, respectively. The gauge fields transform as 
    \mt {
    A^{\rm L}_z &\longmapsto u^{-1} A^{\rm L}_zu+u^{-1}\del _z u , \nl 
    A^{\rm R}_{\ov z }&\longmapsto w^{-1} A^{\rm R}_{\ov z }w+  w^{-1}\del _{\ov z}w.
    \label{eq:Avar}}
    One can check gauge invariance of the action by repeatedly applying the Polyakov-Wiegmann formula~\cite{Klimcik:1994wp,Klimcik:1994up,Polyakov:1984et}
    \begin{equation}\label{eq:polweigmod}
    I[gh]=I[g]+I[h]- \frac 1{\pi}\int _\Sigma \ttr {g^{-1}\del _zg\del_{\ov z}hh^{-1}}\vs,
    \end{equation}
    and using the null condition~\eqref{eq:NGnullcond}. Let us also remind the reader that all throughout our discussion, we will absorb the WZW level into the definition of $\ttr{-}$, as explained in sec.~\ref{s:wzwrecap}.

    \paragraph{}
    Let us now move on to the example of interest. The construction we will use is ubiquitous in the literature (see for example ref.~\cite{Martinec:2017ztd,Martinec:2018nco,Bufalini:2021ndn,Chakraborty:2024mls} and references therein). Since the deformation only affects the $\SU2\times \U 1 $-sector of the string sigma model, we will ignore the remaining ${\rm SL}(2,\mathbb{R})\times {\rm U}(1)^{3}$. The strategy is very similar to the supertube backgrounds of \cite{Martinec:2017ztd,Martinec:2018nco} and the JMaRT solutions of \cite{Bufalini:2021ndn}. We consider the coset 
    \mt { \label{eq:coset}
    \frac {\SU 2\times \U 1 _y\times \U 1 _\sigma\times \mathbb R^+_t}{\U 1 \times \mathbb R ^+}, 
    }
    where $\U 1 _y$ refers to the $S^1\subset T^4$ direction involved in the deformation, while $\sigma$ and $t$ will be free fields which we are adding to the original WZW model. More specifically, $\U 1 _\sigma$ is parametrised by a compact free field $\sigma$ with periodicity $2\pi R_\sigma$, while $\mathbb R^+_t$ will be parametrised by a non compact free field $t$. The fundamental field $g\in \SU 2\times \U 1 _y\times \U 1 _\sigma\times \mathbb R^+_t$ is parametrized as the block-diagonal matrix
    \begin{equation} \label{eq:gSU2U1U1R}
        g =
        \begin{pmatrix}
            g_{\rm su} & & & \\
             & g_{y} & & \\
             & & g_{\sigma} & \\
             & & & g_t
        \end{pmatrix},
    \end{equation}
    with $g_{\rm su}$ given in eq.~\eqref{eq:groupelements} and
    \begin{equation}
         g_{y} = e^{iy^7/R_{y}},\quad g_{\sigma} = e^{i\sigma/R_{\sigma}},\quad g_{t} = e^{t}.
    \end{equation}
    The level of each group factor is defined with the modified trace
    \begin{equation}
        \ttr{M}=
        {\rm Tr}\left[
        \begin{pmatrix}
            k\,\mathds{1}_{\rm su}& & & \\
             & k_{y}R_{y}^{2} & & \\
             & & k_{\sigma}R_{\sigma}^{2} & \\
             & & & k_{t}
        \end{pmatrix}
        \, M \right].
    \end{equation}

    The groups in the denominator of eq.~\eqref{eq:coset} correspond to the null gauging we are performing, with generators 
    \mt { \label{eq:gaugegenerators}
     T^{\rm L} &= \cu\, t_3 + \cy\, t_y + \cs\,t_\sigma + \ct\,t_t,\\
     T^{\rm R} &= \lu \, t _3 + \ls\,t _\sigma + \lt\,t_t,  
    }
    where 
    \mt {
    t_3= \frac 12 \begin{pmatrix}
        i&\\
        &-i
    \end{pmatrix},\quad t _\sigma = \frac i {R_\sigma}, \quad t_y = \frac i {R_y}, \quad t_t=1, 
    }
    appropriately embedded as diagonal blocks of $5\times5$ matrices belonging to the numerator of eq.~\eqref{eq:coset} (analogously to eq.~\eqref{eq:gSU2U1U1R}). The coefficients $l_i, c_i$ are constant and non-vanishing. In particular, $t_3$ generates the $\U1 $ Cartan subgroup of $\SU 2$, while $t_{\sigma,t,y}$ correspond to the relevant free fields, where $\sigma,y^7$ have $2\pi R_{\sigma,y}$ periodicities respectively. The left acting group $G_{\rm L}$ is generated by $T^{\rm L}$, while the right acting one $G_{\rm R}$ by $T^{\rm R}$. Note that since we are gauging a null subgroup, we must impose the null condition~\eqref{eq:NGnullcond}, which translates to the following quadratic equations in the $l_{i},c_{i}$ coefficients 
    \mt {
       - \frac 12 k \lu ^2 - k_\sigma \ls^2 + k_t \lt ^2\overset != 0, \quad - \frac 12 k \cu ^2 - k_y \cy ^2 - k_\sigma \cs ^2 + k_t \ct ^2 \overset != 0.
    \label{eq:nullcond}}
    The gauge parameters $u, \, w $ and fields $A^{\rm L}_{z}, \, A^{\rm R}_{\ov z }$ of eq.~\eqref{eq:gvar} and \eqref{eq:Avar} correspond to 
    \mt { u = e ^{\Lambda^{\rm L}(z,\ov z)T^{\rm L}}, \quad w = e^{ \Lambda^{\rm R}(z,\ov z)T^{\rm R}}, \quad A^{\rm L}_{z} = A^{\rm L}\,T^{\rm L}, \quad A^{\rm R}_{\ov z } = A^{\rm R}\,T^{\rm R}, \label{eq:ourgaugeparam}}
    where $\Lambda^{\rm L}$ and $ \Lambda^{\rm R}   $ are arbitrary functions on the worldsheet. Substituting these expressions into eq.~\eqref{eq:gvar} and \eqref{eq:Avar} gives the following gauge transformations for fields in the gauged sigma model:
    \mt {
        \phi _1 & \longmapsto\phi _1 -\frac 12 (\cu \Lambda^{\rm L}  -\lu  \Lambda^{\rm R}    ),\nl 
        \phi _2 & \longmapsto \phi _2 -\frac 12 (\cu \Lambda^{\rm L}   + \lu  \Lambda^{\rm R}    ), \nl 
        \theta & \longmapsto \theta ,\nl 
        y^7 &\longmapsto y^7- \cy \Lambda^{\rm L}  ,\nl 
        \sigma &\longmapsto \sigma -\cs \Lambda^{\rm L}  +\ls  \Lambda^{\rm R}    , \nl 
        t &\longmapsto  t-\ct \Lambda^{\rm L}  +\lt  \Lambda^{\rm R}    , \nl
        A^{\rm L}&\longmapsto A^{\rm L}+ \del _z \Lambda^{\rm L}  , \nl 
        A^{\rm R} &\longmapsto A^{\rm R} + \del _{\ov z } \Lambda^{\rm R}    .\label{eq:gtrans}
    }
    The explicit gauged sigma model action~\eqref{eq:gagngen} has the expression
    \mt {
         S\big[&g,A^{\rm L}, A^{\rm R}\big]= \int_{\Sigma}\bigg[ \frac{k_{y}}{2\pi}\,\partial_{z} y^7\partial_{\ov z} y^7 + \frac{k_{\sigma}}{2\pi}\,\partial_{z} \sigma\partial_{\ov z} \sigma - \frac{k_{t}}{2\pi}\,\partial_{z} t\partial_{\ov z} t \bigg] \vs\\
         &+ \frac{k}{\pi}\int_\Sigma \Big[\partial_{z}\theta\partial_{\ov z}\theta+\cos^2(\theta)\,\partial_{z}\phi_1\partial_{\ov z}\phi_1+\sin^2(\theta)\,\partial_{z}\phi_2\partial_{\ov z}\phi_2 +\sin^2(\theta)\,\big(\partial_{z}\phi_1\partial_{\ov z}\phi_2-\partial_{z}\phi_2\partial_{\ov z}\phi_1\big)\Big] \vs\\
         &+ \frac 1 \pi \int _\Sigma A^{\rm L}\Big[k_\sigma \cs \ov \del \sigma - k _t \ct \ov \del t+ k_y\cy\ov \del y^7 + k \cu\big(\cos^2(\theta)\,\ov \del \phi _1 + \sin ^2(\theta)\,\ov \del \phi _2 \big)\Big] \vs \nl 
         &+\frac 1 \pi \int _\Sigma A^{\rm R}\Big[ k_t \lt \del t -k_\sigma \ls \del \sigma + k \lu \big(\sin^2(\theta)\,\del \phi _2 - \cos ^2(\theta)\,\del \phi _1\big)\Big]\vs \nl 
         &- \frac 1 {2\pi} \int _\Sigma A^{\rm L}A^{\rm R}\Big[ 2\,k_\sigma \cs \ls - 2\,k_t \ct \lt+ k \cu\lu\big(\cos^2(\theta) -  \sin^2(\theta)\big)\Big] \vs.\label{eq:ouracn}
    }

    \paragraph{}
    Our strategy to identify the background of sec.~\ref{sec:zetadef} with the null-gauged WZW model~\eqref{eq:ouracn} closely follows the following arguments of ref.~\cite{Bufalini:2021ndn,Chakraborty:2024mls}.
    \begin{enumerate}[(i)]
       \item Integrating out the gauge fields $A^{\rm L}$ and $A^{\rm R}$, as these only appear in the action~\eqref{eq:ouracn} algebraically. \label{it:intout}
       \item Gauge fixing $\sigma = t =0$. \label{it:gaugefix}
       \item Carefully tune the gauge group coefficients $c_i$ and $l_i$ to recover the background~\eqref{eq:zetaparamin10D}. \label{it:fixcoef}
    \end{enumerate}
    We will perform this strategy explicitly in sec~\ref{sec:sugrarec}, and we will discuss here how the possibility to perform step~\ref{it:gaugefix} and gauge invariance constrain the parameters $c_i$ and $l_i$.

    \subsection{Constraints from gauge fixing and large gauge transformations}
    In order to appropriately gauge fix $\sigma = t =0$, one must ensure that the gauge group has the correct topology, namely 
    \mt { \U 1 \times \mathbb R ^+. }
    More concretely, one has to realise that while the $t$ field needs to be periodic in the $x_2$ worldsheet coordinate, the \textit{compact} field $\sigma$ also admits configurations with non vanishing winding. Gauge fixing $\sigma$ to $0$ is equivalent to the existence of a class of large gauge transformations \cite{Bufalini:2021ndn,Chakraborty:2024mls}, which we will now derive explicitly. In turn, the existence of this class of transformations will constrain some of the gauge group parameters $c_i$, $l_i$ in a specific way \cite{Bufalini:2021ndn, Chakraborty:2024mls,Martinec:2018nco}.

    Let us consider the most general $\sigma$ field configuration with winding number $n$,
    \begin{equation}\label{eq:genwind}
        \sigma _n = \sigma _0 + nR _\sigma \,x_{2},
    \end{equation}
    where $\sigma _0$ is a periodic function with respect to $x_{2}$. To see that this exhausts all possibilities simply note that if $\sigma _n$ is some configuration with winding number $n$, then by definition we have 
    \begin{equation}
        \sigma _n(x_1,x_2+2\pi)= \sigma _n (x_1.x_2)+ 2\pi n R_\sigma,
    \end{equation}
    and 
    \begin{equation}
        \sigma _0=\sigma _n - nR _\sigma \,x_{2}
    \end{equation}
    is periodic. We can now think about how to fix the gauge $\sigma =t=0$. Suppose that the periodic part $\sigma_0$ of~$\sigma$ has been fixed to 0 by gauge parameters $\Lambda^{\rm L}  _0$ and $\Lambda^{\rm R}_0$. Since $\sigma_0 $ and $t$ have no winding, then $\Lambda^{\rm L}_0$ and $\Lambda^{\rm R}_0$ must be periodic functions. Now consider adding winding as in eq.~\eqref{eq:genwind}, and introduce gauge parameters 
    \begin{equation}
        \Lambda^{\rm L}  = \Lambda^{\rm L}  _0 + \Lambda^{\rm L}  _n, \quad  \Lambda^{\rm R}    =  \Lambda^{\rm R}    _0 +  \Lambda^{\rm R}    _n.
    \end{equation}
    Gauge fixing $\sigma$ and $t$ to $0$ amounts, given the gauge transformations~\eqref{eq:gtrans}, to solving the linear system
    \begin{equation}\label{eq:gauge_cond}
        \begin{split}
            \cs \Lambda^{\rm L}_n -\ls  \Lambda^{\rm R}    _n&= R_\sigma n x_2, \nl 
            -\ct \Lambda^{\rm L}_n +\lt  \Lambda^{\rm R}   _n&=0.
        \end{split}
    \end{equation}
    Note that one can restrict to the case $n=1$, since higher winding will simply correspond to applying the same gauge transformation $n$ times, namely $\Lambda^{\rm L}  _n = n\,\Lambda^{\rm L}_1$ and $\Lambda^{\rm R}_n = n\,\Lambda^{\rm R}_1$. The $n=1$ system then implies that being allowed to gauge fix $\sigma = t=0$ is \textit{equivalent} to the existence of large gauge transformations
    \begin{equation} \label{eq:large_g}
        \Lambda^{\rm L} = \frac {\lt R_\sigma }{\lt\cs-\ls\ct}x_2, \quad  \Lambda^{\rm R} = \frac {\ct R_\sigma }{\lt\cs-\ls\ct}x_2.
    \end{equation}
    Using the gauge transformations~\eqref{eq:gtrans}, these large gauge transformations act as follows on the remaining fields: 
    \begin{equation}\label{eq:gtrans_2}
        \begin{split}
            \phi _1 & \longmapsto\phi _1 - \frac{R_\sigma}{2}\,\frac {\lt\cu-\lu\ct}{\lt\cs-\ls\ct}\,x_2,\nl 
            \phi _2 & \longmapsto \phi _2 - \frac{R_\sigma}{2}\,\frac {\lt\cu+\lu\ct}{\lt\cs-\ls\ct}\,x_2\nl 
            \theta & \longmapsto \theta ,\nl 
            y^7 &\longmapsto y^7 - \frac {\lt\cy R_\sigma}{\lt\cs-\ls\ct}\,x_2 .
        \end{split}
    \end{equation}
    As the worldsheet coordinate $x_2$ is not a globally defined function on $\Sigma$, eq.~\eqref{eq:gtrans_2} has to respect the periodicity of each individual field. This imposes the constraints
    \begin{subequations}\label{eq:gconsts}
       \begin{align}
           R_\sigma\,\frac{\lt\cu}{\lt\cs-\ls\ct}&= n_1+n_2, \label{eq:gconstscu} \nl
           R_\sigma\,\frac{\lu\ct}{\lt\cs-\ls\ct}&= n_2-n_1, \label{eq:gconstslu} \nl
           R_\sigma\,\frac{\lt\cy}{\lt\cs-\ls\ct}&=n_y R_y, \label{eq:gconstscy}
       \end{align}
    \end{subequations}
    where $n_{1,2,y}$ are all integers. Eq.~\eqref{eq:gconsts} give the constraints that the gauge coefficients $l_{i}, c_{i}$ have to satisfy to make it possible to gauge fix $\sigma$ and $t$ to $0$.

    \subsection{Constraints from gauge invariance}
    In this section we will examine the gauge invariance of the model. As discussed in sec.~\ref{sec:NG}, the gauged WZW model~\eqref{eq:gagngen} is invariant under the null gauge transformations~\eqref{eq:gvar} and~\eqref{eq:Avar}. In particular, the action is \textit{exactly} invariant, there seem to be no total derivatives. However, when integrating the WZ term and writing the full action in two dimensions schematically as in eq.~\eqref{eq:gensigma}, we see that it is still possible for the $B$ field to be shifted by a total derivative under gauge transformations. This is exactly what happens when one tests gauge invariance naively in the two dimensional model by substituting the gauge transformations~\eqref{eq:gtrans} into the action~\eqref{eq:ouracn} using the null conditions~\eqref{eq:nullcond}:
    \mt{
    \delta_{\Lambda^{\rm L}, \Lambda^{\rm R}} S&=\frac i {4\pi }\int_{\Sigma} \bigg[{\rm d}\Lambda^{\rm L}  \wedge \Big(k_\sigma \cs \,{\rm d}\sigma - k_t \ct \,{\rm d}t + k_y \cy \,{\rm d}y^7 + k\cu \,{\rm d}\phi_1\Big) \\
     & \qquad \qquad + {\rm d} \Lambda^{\rm R} \wedge \Big(k_\sigma \ls \,{\rm d}\sigma - k_t \lt \,{\rm d}t+ k \lu \,{\rm d}\phi_1\Big) \\
     & \qquad \qquad + \frac{1}{2}\,\Big(k\cu \lu + 2 k_\sigma \cs \ls- 2 k_t \ct \lt\Big){\rm d}\Lambda^{\rm L}  \wedge {\rm d}  \Lambda^{\rm R}\bigg]   .\label{eq:T2const}
    }
    This is consistent with gauge transformations of the $B$-field in supergravity
    \mt {B \longmapsto B+ {\rm d} \lambda_{(1)},}
    with $\lambda _{(1)}$ a (local) 1-form on the target space. This behaviour of the $B$-field under gauge transformations together with the existence of the large gauge transformations~\eqref{eq:large_g} further constrain the gauge coefficients. Indeed, the integral of $B$-field gauge transformations must be such that
    \begin{equation}
        \delta_{\Lambda^{\rm L}, \Lambda^{\rm R}} S \in 2\pi i \mathbb Z
    \end{equation}
    in order to consistently quantise the sigma model, \textit{i.e.} such that the path integral remains invariant~\cite{Alvarez:1984es,Gawedzki:1988}. If $\Lambda^{\rm L}  $ and $ \Lambda^{\rm R}$ are \textit {periodic} functions, then the variation~\eqref{eq:T2const} is the integral of an exact form, and it vanishes identically for any topology of $\Sigma$. However, this is not guaranteed for the large gauge transformations~\eqref{eq:large_g}. We study in the following the contribution from each field individually, assuming that the constraints~\eqref{eq:gconsts} are satisfied.

    \paragraph{\boldmath ${\rm d}\phi_1$ term}
    For the large gauge transformations~\eqref{eq:large_g}, the term of eq.~\eqref{eq:T2const} proportional to ${\rm d}\phi _1$ gives 
    \begin{equation}
    \begin{split}
        \frac i {4\pi }\int_{\Sigma} (k \cu {\rm d}\Lambda^{\rm L}  + k\lu {\rm d} \Lambda^{\rm R})\wedge {\rm d}\phi _1 &= \frac {ik}{4\pi}\, \frac {R_\sigma (\lt\cu+\lu\ct)}{\lt\cs-\ls\ct}\int_{\Sigma} {\rm d}x_2 \wedge {\rm d}\phi _1= -\frac {ik}{2\pi}\,n_2 \int_{\Sigma}{\rm d}^2x\ \del_1\phi_1,
    \end{split}
    \end{equation}
    where $\del _1= \partial _{x_1}$ and we used eq.~\eqref{eq:gconstscu} and~\eqref{eq:gconstslu}. If the worldsheet $\Sigma$ is a cylinder $\mathbb R\times S^1$, we will assume that the field $\phi _1 $ decays sufficiently fast at $x_1\rightarrow \infty$, and the integral vanishes. However, if one takes $\Sigma$ to be a flat (square) torus $T^2$, the field $\phi _1$ is allowed to wind $w_1\in \mathbb Z$ times  around the $x_1$ direction on $T^2$, $\phi_{1}(x_1+2\pi,x_{2})\sim \phi_{1}(x_1,x_{2})+2\pi w_{1}$, so the integral becomes
    \begin{equation}
        \frac i {4\pi }\int_{\Sigma} (k \cu {\rm d}\Lambda^{\rm L}  + k\lu {\rm d} \Lambda^{\rm R})\wedge {\rm d}\phi _1 = -2i\pi \,kn_2w_1.
    \end{equation}
    Given that $k$, $n_2$ and $w_1$ are all integers, this term does not contribute to the path integral.

    \paragraph{\boldmath ${\rm d}y^7$ term}
    Now we will look at the ${\rm d}y^7$ contribution, which with eq.~\eqref{eq:large_g} and~\eqref{eq:gconstscy} gives:
    \begin{equation}
        \begin{split}
            \frac i {4\pi}k_y \cy\int_{\Sigma} {\rm d}\Lambda^{\rm L}  \wedge  {\rm d}y^7&= -\frac i {4\pi}k_yn_y R_y\int_{\Sigma}{\rm d}^2x\ \del _1y^7.
        \end{split}
    \end{equation}
    Similarly to the ${\rm d}\phi_1$ case, if we consider a cylindrical worldsheet, the integral vanishes identically. Assuming a flat torus where $y^7(x_1+2\pi,x_{2})\sim y^7(x_1,x_{2})+2\pi w_yR_y$, $\forall w_{y}\in\mathbb{Z}$, the ${\rm d}y^7$ term evaluates to 
    \mt {\frac i {4\pi}k_y \cy\int_{\Sigma} {\rm d}\Lambda^{\rm L}  \wedge  {\rm d}y^7= -2i\pi\,\frac{k_yn_yR_y^2}{2}\,w_y,}
    and hence imposes the quantisation condition
    \begin{equation}\label{eq:T2yconst}
        \frac{k_y n_y R_y^2}{2}= q_{y}\in \mathbb Z.
    \end{equation}

    \paragraph{\boldmath ${\rm d}\sigma$ term}
    Finally, we move onto the term involving ${\rm d}\sigma$. The case where $\Sigma=\mathbb R \times S^1$ is again trivial exactly the same way as the ${\rm d}\phi _1$ and ${\rm d}y^7$ contributions are. Let us only look at the square torus calculation, where $\sigma (x_1+2\pi,x_{2})=\sigma (x_1,x_{2})+2\pi w_\sigma R_\sigma$, $\forall w_{\sigma}\in\mathbb{Z}$:
    \begin{equation}
    \begin{split}
        \frac i {4\pi}\int_{\Sigma} (k_\sigma \cs {\rm d}\Lambda^{\rm L} + k_\sigma \ls {\rm d} \Lambda^{\rm R}    )\wedge {\rm d}\sigma &= \frac i {4\pi }k_\sigma \frac {R_\sigma (\lt\cs + \ls\ct)}{\lt\cs-\ls\ct}\int_{\Sigma} {\rm d}x_2\wedge {\rm d}\sigma \nl
        &= -2i\pi\,\frac{w_\sigma k_\sigma R_\sigma^2}{2}\,\frac {\lt\cs+\ls\ct}{\lt\cs-\ls\ct}.
    \end{split}
    \end{equation}
    One then has to impose the following condition on $\cs$:
    \begin{equation}\label{eq:c3const}
    \cs = \frac{\ls\ct}{\lt}\,\frac {2 q_{\sigma} + k_\sigma R_{\sigma }^2}{2q_{\sigma} - k_\sigma R_\sigma ^2},
    \end{equation}
    where $q_{\sigma}\in\mathbb{Z}$ is some integer.

    \paragraph{}
    Let us also stress that the ${\rm d}\Lambda^{\rm L}\wedge{\rm d}\Lambda^{\rm R}$ term vanishes for the large gauge transformations~\eqref{eq:large_g}, and the ones proportional to ${\rm d}t$ will vanish at any genus since the $t$ field is non compact and hence cannot wind. It is worth emphasizing that the  constraints \eqref{eq:T2yconst} and \eqref{eq:c3const} appear at \textit{string} one-loop. Therefore, they are invisible in supergravity, and cannot be detectected by $\alpha'$ corrections either.

\section{Reproducing the supergravity deformation} \label{sec:sugrarec}
   \subsection{\texorpdfstring{$\zeta$}{zeta}-deformed background from null-gauged WZW model}

    As anticipated, our goal is to understand how the supergravity background~\eqref{eq:zetaparamin10D} can be realised on the string worldsheet as the null-gauged WZW model of sec.~\ref{sec:NG}. We will do so following the sequence of steps~\ref{it:intout}\,--\,\ref{it:fixcoef} described at the end of sec.~\ref{sec:NG}. Note that in doing so, we will have to pay close attention to the constraints~\eqref{eq:gconsts}, \eqref{eq:T2yconst} and \eqref{eq:c3const}.

    The calculations are made easier as the symmetries we gauge are abelian. Let's start with step~\ref{it:intout}. Varying the gauge fields in eq.~\eqref{eq:gagngen} leads to the equations of motion
    \mt {A^{\rm L}\,\ttr {T^{\rm R} g^{-1}T^{\rm L}g}+ \ttr {T^{\rm R} g^{-1}\del _z g}&=0, \nl 
        A^{\rm R}\,\ttr {T^{\rm R} g^{-1}T^{\rm L}g} - \ttr { T^{\rm L} \del _{\ov z} gg^{-1}}&=0, \label{eq:gfieldeom}
    }
    where we parametrised the gauge fields $A^{\rm L,R}_{z,\ov{z}}$ as in eq.~\eqref{eq:ourgaugeparam}. Solving these equations for $A^{\rm L}$ and $A^{\rm R}$ and substituting the solutions back into the action~\eqref{eq:gagngen} leads to the deformed action
    \mt{S_{\rm def}= I[g]+ \frac 1{\pi }\int _\Sigma\frac 1 {\ttr {T^{\rm R} g^{-1}T^{\rm L}g}}\ttr {T^{\rm L} \del_{\ov z} g g^{-1}}\,\ttr {T^{\rm R}\, g^{-1}\del_z g}\vs.\label{eq:Sint}} 
    Doing that explicitly in the action~\eqref{eq:ouracn} and gauge fixing $\sigma =t =0$ (step~\ref{it:gaugefix}) we obtain the deformed action
    \begin{equation} \label{eq:WZWT4RUdef}
      \begin{aligned}
         S_{\rm def} &= \int_{\Sigma}\vs\ \Bigg\{\frac{k}{\pi}\,\Bigg[\partial_{z}\theta\partial_{\ov{z}}\theta+\frac{1}{\Gamma}\,\bigg(\frac{k\lu\cu}{2} - k_{\sigma}\ls\cs + k_{t}\lt\ct\bigg)\cos^2(\theta)\,\partial_{z}\phi_1\partial_{\ov{z}}\phi_1 \\
         &\qquad\qquad\quad\quad+\frac{1}{\Gamma}\,\bigg(-\,\frac{k\lu\cu}{2} - k_{\sigma}\ls\cs + k_{t}\lt\ct\bigg)\sin^2(\theta)\,\partial_{z}\phi_2\partial_{\ov{z}}\phi_2 \\
         &\qquad\qquad\quad\quad +\frac{1}{\Gamma}\,\bigg(\frac{k\lu c_{\rm su}}{2} - k_{\sigma}\ls\cs + k_{t}\lt\ct \bigg)\sin^2(\theta)\,\big(\partial_{z}\phi_1\partial_{\ov{z}}\phi_2-\partial_{z}\phi_2\partial_{\ov{z}}\phi_1\big)\Bigg]\\
         &\qquad\qquad\quad + \frac{k_{y}}{2\pi}\, \partial_{z} y^7\partial_{\ov{z}} y^7 + \frac{kk_{y}}{\pi}\,\frac{\lu\cy}{\Gamma}\,\bigg[\cos^{2}(\theta) \,\partial_{z} \phi_{1}\partial_{\ov{z}} y^7 - \sin^{2}(\theta)\,\partial_{z} \phi_{2}\partial_{\ov{z}} y^7\bigg] \Bigg\},
      \end{aligned}
    \end{equation}
    where
    \begin{equation}
      \Gamma = -\frac{k\lu\cu}{2}\cos(2\theta) - k_{\sigma}\ls\cs + k_{t}\lt\ct.
    \end{equation}

    We are then left with comparing the action~\eqref{eq:WZWT4RUdef} with the sigma model action we would get by substituting the supergravity background~\eqref{eq:zetaparamin10D} into the generic expression~\eqref{eq:gensigma}. As in the undeformed case discussed in sec.~\ref{sec:SL2SU2U14WZW}, analysing the $\partial_{z}\theta\partial_{\ov{z}}\theta$ and $\partial_{z}y^7\partial_{\ov{z}}y^7$ terms imposes the levels $k$ and $k_{y}$ to be fixed as in eq.~\eqref{eq:levelroundback}. Considering now the term $\partial_{z} \phi_{1}\partial_{\ov{z}} y^7$, we get the condition
    \begin{equation}
       \frac{kk_{y}\,\lu\cy}{-\frac{k\lu\cu}{2}\cos(2\theta) - k_{\sigma}\ls\cs + k_{t}\lt\ct} = \frac{2\,\ell_{\rm AdS}R\zeta}{\frac{\zeta^{2}}{2}\cos(2\theta)+1+\frac{\zeta^{2}}{2}},
    \end{equation}
    which, together with the eq.~\eqref{eq:levelroundback}, imposes
    \begin{subequations} \label{eq:matchsol}
       \begin{align}
          k &= \ell_{\rm AdS}^{2}, \label{eq:matchsolk}\\
          k_{y} &= 2R^{2}, \label{eq:matchsolky}\\
          \frac{\cu}{\cy} &= -\,\frac{R}{\ell_{\rm AdS}}\,\zeta, \label{eq:matchsolcucy}\\
          \frac{k_{\sigma}\ls\cs - k_{t}\lt\ct}{\lu\cu} &= \frac{\ell_{\rm AdS}^{2}}{2}\,\frac{2+\zeta^{2}}{\zeta^{2}} \label{eq:matchsol4}.
       \end{align}
    \end{subequations}
    These conditions are necessary and sufficient to match all other terms of the background. Together with the null condition~\eqref{eq:nullcond}, they put strong constraints on the coefficients $l_{i}, c_{i}$. We derive some of these constraints in app.~\ref{app:speccomput}.
    
   \subsection{Discretisation of \texorpdfstring{$\zeta$}{zeta}}
   Eq.~\eqref{eq:matchsol} involves gauging coefficients $l_{i}, c_{i}$ which are constrained by the null condition \eqref{eq:nullcond}. In addition, these coefficients need to satisfy the non trivial conditions~\eqref{eq:gconsts}, \eqref{eq:T2yconst} and~\eqref{eq:c3const} to ensure that the orbit of the large gauge transformations~\eqref{eq:large_g} exists. This is crucial, as the existence of these orbits is needed to gauge fix $\sigma =t=0$. We will now analyse the consequences of all these different conditions in detail. In particular, we will see that they effectively ``discretise'' the deformation.

   Let us first note that the ratio $\cy/\cu$ is constrained both by eq.~\eqref{eq:gconsts} and~\eqref{eq:matchsolcucy}, leading to the equality 
   \begin{equation}
       \zeta = -\,\frac{n_1+n_2}{n_y RR_y}\,\ell_{\rm AdS}.
   \end{equation}
   In addition, the product $RR_{y}$ is constrained by the condition~\eqref{eq:T2yconst} imposed by gauge invariance of the theory on $T^2$ and by the matching conditions~\eqref{eq:matchsolky}:
   \begin{equation} \label{eq:nyRRY}
       n_y (RR_y)^2= q_{y}, 
   \end{equation}
   which also constrains $n_{y}$ and $q_{y}$ to have the same sign. Combining all of these restrictions gives the following expression of $\zeta$, in terms of the integers $n_1, n_2, n_{y},q_{y}\in\mathbb{Z}$ and the ${\rm SU}(2)$ level $k=\ell_{\rm AdS}^{2}\in\mathbb{N}$:
   \begin{equation} \label{eq:diszeta}
      \zeta = - \frac{n_1+n_2}{n_y}\,\sqrt{\frac{kn_y}{q_{y}}}.
   \end{equation}
   As anticipated earlier, the existence of an orbit of large gauge transformations together with gauge invariance of the sigma model on the torus impose highly non trivial conditions on the allowed values of the deformation parameter: the deformation becomes discrete. This effect cannot be probed in supergravity, even when higher-derivative effects are included.

   We will now focus on the null conditions~\eqref{eq:nullcond}. Accounting for the constraints~\eqref{eq:gconstscu},\eqref{eq:gconstslu} and~\eqref{eq:c3const}, we derive the following relations between $\lu$, $\ls$, $\cu$, $\cy$ and $\cs$:
   \begin{equation} \label{eq:relcl}
      \lu = 2\,k_{\sigma}\ls R_{\sigma}\,\frac{n_{2}-n_{1}}{2q_{\sigma}-k_{\sigma}R_{\sigma}^{2}}, \quad \cu = 2\,k_{\sigma}\cs R_{\sigma}\,\frac{n_{1}+n_{2}}{2q_{\sigma}+k_{\sigma}R_{\sigma}^{2}}, \quad \cy = 2\,k_{\sigma}\cs R_{\sigma}\,\frac{n_{y}R_{y}}{2q_{\sigma}+k_{\sigma}R_{\sigma}^{2}}.
   \end{equation}
   Using this first equality, the null condition~\eqref{eq:nullcond} for the $l_i$ parameters is solved by setting
   \begin{equation} \label{eq:lt2}
       k_{t}\lt^{2} = k_{\sigma}\ls^{2}\,\Bigg[1+2kk_{\sigma}R_{\sigma}^{2}\,\bigg(\frac{n_1-n_2}{2q_{\sigma}-k_\sigma R_\sigma ^2}\bigg)^2\Bigg],
   \end{equation} 
   which, together with eq.~\eqref{eq:nyRRY} and~\eqref{eq:relcl}, turns the $c_{i}$ condition into the integer equation
   \begin{equation}\label{eq:nullc}
       q_{\sigma} + kn_1n_2+ n_yq_{y} =0,
   \end{equation}
   which can be solved by tuning the value of $q_{\sigma}$.

   Finally, the last constraint to be solved is eq.~\eqref{eq:matchsol4}. Combining eq.~\eqref{eq:c3const}, \eqref{eq:diszeta}, \eqref{eq:relcl}, \eqref{eq:lt2} and~\eqref{eq:nullc}, the constraint fixes the value of $k_\sigma R_{\sigma}^{2}$ to
   \mt { k_\sigma R_\sigma^2 &= -2n_2\left( \frac {2n_yq_{y}}{n_1+n_2}+kn_2\right ).}

   \paragraph{}
   Before moving on to the analysis of the spectrum of the theory, let us summarise the mechanism which has discretised (at least a sector) of the conformal manifold of ref.~\cite{Eloy:2023acy,Eloy:2024lwn}.
   \begin{itemize}
       \item The $\zeta$-deformation of ref.~\cite{Eloy:2023acy} can be realised as a null-gauged WZW model by coupling two extra free bosons, $t$ and $\sigma$, to the $\SU 2 \times \U1$ sector of the sigma model and then gauging two specific null directions. The metric and $B$-field of eq.~\eqref{eq:zetaparamin10D} are recovered explicitly by integrating out the gauge fields and fixing the gauge $t=\sigma=0$.
       \item Fixing the gauge $t =\sigma=0$ is equivalent to the existence of an orbit of large gauge transformations. These impose the set of classical constraints~\eqref{eq:gconsts} on the gauging parameters. In practice, this imposes a constraint on the periodicity of $y^7$  (the $T^4$ direction which mixes with the $S^3$ coordinates). 
       \item Gauge invariance of the resulting sigma model on a torus is more subtle due to the possibility of compact fields to wind in the $x_{1}$ direction.  This introduces the extra constraints~\eqref{eq:T2yconst} and~\eqref{eq:c3const} which are invisible in supergravity, even including higher-derivative corrections. 
       \item Accounting for all the constraints leads to eq.~\eqref{eq:diszeta}, which expresses the deformation parameter $\zeta$ in terms of a set of integer parameters.  
   \end{itemize}

   \subsection{Recovering the supergravity spectrum} \label{sec:sugraspec}

   We now compute the spectrum  of the full model with coset
   \begin{equation}
      {\rm SL}(2,\mathbb{R}) \times {\rm U}(1)^{3} \times \frac{\SU 2\times \U 1 _y\times \U 1 _\sigma\times \mathbb R^+_t}{\U 1 \times \mathbb R ^+}.
   \end{equation}
   To do so, we will fix a different gauge, namely $A^{\rm L}=A^{\rm R}=0$, keeping the constraints of sec.~\ref{sec:sugrarec}. The currents of the $\U 1 _\sigma$ and $\mathbb R^+_t$ sectors are
   \begin{equation}\label{eq:currentssigmat}
    \begin{split}
              j_{\sigma} = ik_{\sigma}\,\partial \sigma, \quad \ov j_{\sigma} &= ik_{\sigma}\,\ov\partial \sigma, \quad j_{t} = -ik_{t}\,\partial t, \quad \ov j_{t} = -ik_{t}\,\ov\partial t,\nl
              j_y&=i k_y \del y^7, \quad \ov j _y = i k_y \ov \del y^7. 
    \end{split}
   \end{equation}
   Their quantum numbers are $p_{\sigma},w_{\sigma}\in\mathbb{Z}$ and $E\in\mathbb{R}$, with
   \begin{equation} \label{eq:eigenvaluessigmat}
     \begin{gathered}
         j_{\sigma\,0}\ket{p_{\sigma},w_{\sigma}} = P_{\sigma}\ket{p_{a},w_{a}},  \quad \ov j_{\sigma\,0}\ket{p_{\sigma},w_{\sigma}} = \ov{P}_{\sigma}\ket{p_{\sigma},w_{\sigma}}, \quad j_{t\,0}\ket{E} = E\ket{E}, \quad \ov{j}_{t\,0}\ket{E} = E\ket{E},
     \end{gathered}
   \end{equation}
   with
   \begin{equation} \label{eq:Psigma}
      P_{\sigma} = \frac{p_{\sigma}}{R_{\sigma}} + \frac{w_{\sigma} k_{\sigma}R_{\sigma}}{2} \quad {\rm and} \quad \ov{P}_{\sigma} = \frac{p_{\sigma}}{R_{\sigma}} - \frac{w_{\sigma} k_{\sigma}R_{\sigma}}{2}.
   \end{equation}

   Given the gauging of the subgroups generated by $T^{\rm L,R}$ of eq.~\eqref{eq:gaugegenerators}, the path integral of the gauged theory must include ghost contributions. The BRST operator ${\cal Q}$ defining the physical states then takes the form\footnote{This is the Noether charge with respect to the BRST symmetry of the WZW model with the ghost constributions.}
   \begin{equation} \label{eq:BRSTch}
      {\cal Q} = Q + \ov{Q} = :cJ:_0 + :\ov c\ov J:_0,
   \end{equation}
   with the gauged currents
   \begin{equation} \label{eq:gaugedcurrents}
       \begin{aligned}
           J &= -i\,\ttr{T^{\rm R} \partial g g^{-1}} = \lu\,j^{3}_{\rm su} + \ls\,j_{\sigma} + \lt\,j_{t},\\
           \ov J &= i\,\ttr{T^{\rm L} g^{-1} \ov\partial g} = \cu\,\ov{j}^{3}_{\rm su} - \cy\,\ov j_{y} - \cs\,\ov j_{\sigma} - \ct\,\ov j_{t}.
       \end{aligned}
   \end{equation}
   The different currents are introduced in eq.~\eqref{eq:currentsSU}, \eqref{eq:currentsy} and~\eqref{eq:currentssigmat}. Physical states $\ket{\rm phys}$ must be gauge invariant, which imposes the condition\footnote{This can be seen by applying the K.O. quartet mechanism explained in appendix \ref{app:d0coho} to the operators $\{{\cal Q},b_0\}=J_0$ and $\{{\cal Q },\ov b_0\}=\ov J_0$.}
   \begin{equation} \label{eq:physstate}
      J_0\ket{\rm phys} = \ov{J}_0\ket{\rm phys} = 0.
   \end{equation}

   We focus on the supergravity spectrum, without windings and spectral flow. Physical states are then labelled by the quantum numbers $h,j,m, \ov{m}, p_{7}, p_{\sigma}$ and $E$. For the full gauged WZW model, the Virasoro constraint~\eqref{eq:VirasoroConstraints2} becomes
   \begin{equation} \label{eq:defVirasoroConstraintsSUGRA}
      -\frac{h(h-1)}{k} + \frac{j(j+1)}{k} + \frac{1}{2k_{y}R_{y}^{2}}\sum_{a=4}^{7} p_{a}^{2} + \frac{1}{2k_{\sigma}R_{\sigma}^{2}}\,p_{\sigma}^{2} - \frac{1}{2k_{t}}\,E^{2} = 0.
   \end{equation}
   The sign of the term coming from the $\mathbb{R}_{t}$ sector is different from the others because of the sign of its kinetic term in the action~\eqref{eq:ouracn}. Physical fields must also be annihilated by the gauged currents as in eq.~\eqref{eq:physstate}. Using eq.~\eqref{eq:su2prim}, \eqref{eq:eigenvaluesy} and~\eqref{eq:eigenvaluessigmat}, they must then satisfy 
   \begin{equation} \label{eq:constraintBRST}
      \begin{aligned}
         \lu \,m  + \lt\,E + \ls\,\frac{p_{\sigma}}{R_{\sigma}} = 0,\\
         \cu \,\ov{m} - \cy\,\frac{p_y}{R_{y}} - \ct\,E - \cs\,\frac{p_{\sigma}}{R_{\sigma}} = 0.
      \end{aligned}
   \end{equation}
   The supergravity spectrum is then given by fixing the values of $E$ and $p_{\sigma}$ using eq.~\eqref{eq:constraintBRST}, and then solving eq.~\eqref{eq:defVirasoroConstraintsSUGRA} with parameters reproducing the deformations, \textit{i.e.} constrained by eq.~\eqref{eq:matchsol}. 
   This computation reproduces exactly the spectrum~\eqref{eq:spectrumshiftzeta} of the deformed supergravity background, as we show in app.~\ref{app:speccomput}.

   \paragraph{}
   Note that the eq.~\eqref{eq:constraintBRST} constrains the ${\rm U}(1)_{\sigma}$ charge $p_{\sigma}$, as is spelled out in eq.~\eqref{eq:constps}. Using the relations~\eqref{eq:c3const} and~\eqref{eq:relcl}, this constraint takes the form\footnote{If one adds to eq.~\eqref{eq:constraintBRST} windings $w_{\sigma}$, as in eq.~\eqref{eq:Psigma}, the eq.~\eqref{eq:psigma} becomes $p_{\sigma} = m\,(n_{2}-n_{1}) + \ov{m}\,(n_{1}+n_{2}) -p_{7}\,\frac{n_{y}}{R_{y}} + w_y\,\frac {q_y}{R_y} + w_{\sigma}q_{\sigma}$. This does not further constrain the parameters.}
   \begin{equation} \label{eq:psigma}
       p_{\sigma} = m\,(n_{2}-n_{1}) + \ov{m}\,(n_{1}+n_{2}) -p_{7}\,\frac{n_{y}}{R_{y}}+w_y\,\frac {q_y}{R_y}.
   \end{equation}
   In this expression, we have added the winding number $w_{y}$ of the $y^7$ direction to eq.~\eqref{eq:constraintBRST} and~\eqref{eq:constps} using eq.~\eqref{eq:eigenvaluesy}. As the quantum numbers $p_{\sigma}$, $p_{7}$, $w_y$, $m$ and $\ov{m}$ labelling the physical states are integers and half-integers, respectively, eq.~\eqref{eq:psigma} further constrains the deformation parameters as follows: $n_{1}$ and $n_{2}$ need to be of same parity, and
   \begin{equation}\label{eq:nyqyconst}
       \frac{n_{y}}{R_{y}} = \Q\in\mathbb{Z}, \quad \frac {q_y}{R_y}=\PP\in \mathbb Z.
   \end{equation}
   This imposes the extra condition 
   \mt {\PP\, n_y- \Q \,q_y=0.\label{eq:gcd}}
   Let us analyse eq.~\eqref{eq:gcd} and introduce the greatest common divisor of $n_y$ and $q_y$:
   \mt{\Upsilon= {\rm gcd}(n_y,q_y).}
   Upon dividing by $\Upsilon$, eq.~\eqref{eq:gcd} reduces to 
   \mt {\PP\, n_y'- \Q \,q_y'=0,}
   where $n_y'$ and $q_y'$ are coprime. This implies that $\PP= a \,q_y'$ and $\Q=a\, n_y'$, where $a$ is an integer. We then see that for a given choice of $n_y$ and $q_y$, all the solutions of eq.~\eqref{eq:gcd} take the form
    \mt{\PP= a \,\frac {q_y}\Upsilon, \quad \Q= a \, \frac {n_y}\Upsilon, \quad a\in \mathbb{Z}.\label{eq:PQsols}}
   Eq.~\eqref{eq:nyqyconst} together with eq.~\eqref{eq:nyRRY} imply that the $S^{1}$ radius $R$ of the $y^{7}$ coordinate gets discretised\footnote{In addition, eq.~\eqref{eq:nyqyconst} and~\eqref{eq:PQsols} put an upper bound on the value of $R_y = \frac \Upsilon {a}$. }:
   \begin{equation}
       R = \frac{a}{\Upsilon}\,\sqrt{\frac{q_{y}}{n_{y}}}.
   \end{equation}
   We stress that this is a constraint on the $y^{7}$ coordinate only, the radii of the $T^{3}$ torus parametrised by $y^{4},y^{5}$ and $y^{6}$ is not deformed and can be tuned continuously.

   \paragraph{}
   Taking into account all constraints, the remaining free parameters are
   \begin{equation}
      k=\ell_{\rm AdS}^{2}\in\mathbb{N},\quad  n_{1}\in\mathbb{Z},\quad  n_{2}\in\mathbb{Z}, \quad n_{y}\in\mathbb{Z},\quad  q_{y}\in\mathbb{Z},\quad a\in\mathbb{Z},\quad c_{\sigma},\quad l_{\sigma},\quad k_{\sigma}\quad {\rm and} \quad k_{t},
   \end{equation}
   with $n_{y}$ and $q_{y}$ having the same sign while $n_{1}$ and $n_{2}$ have the same parity. The deformation parameters then have the following expressions:
   \begin{equation}
      \begin{aligned}
         \zeta &= - \frac{n_1+n_2}{n_y}\,\sqrt{\frac{n_y}{q_{y}}}\,\ell_{\rm AdS}, \\
         R &= \frac{a}{\Upsilon}\,\sqrt{\frac{q_{y}}{n_{y}}}, \\
         R_{y} &= \frac{\Upsilon}{a},
      \end{aligned}
   \end{equation}
   where $\Upsilon= {\rm gcd}(n_y,q_y)$, while the rest of the parameters are fixed as
   \begin{equation}
      \begin{aligned}
         k_{y} &= 2\,\frac{a^{2}}{\Upsilon^{2}}\frac{q_{y}}{n_{y}}, \\
         R_{\sigma} &= \sqrt{\frac{-2\,n_{2}\big(n_{2}(n_{1}+n_{2})\,\ell_{\rm AdS}^{2}+2\,n_{y}q_{y}\big)}{k_{\sigma}(n_{1}+n_{2})}}, \\
         q_{\sigma} &= -n_{1}n_{2}\,\ell_{\rm AdS}^{2} - n_{y}q_{y}, \\
         \lu &= \frac{\sqrt{-2\,k_{\sigma}n_{2}\,(n_{1}+n_{2})\big(n_{2}(n_{1}+n_{2})\,\ell_{\rm AdS}^{2}+2\,n_{y}q_{y}\big)}}{n_{2}(n_{1}+n_{2})\,\ell_{\rm AdS}^{2}+n_{y}q_{y}}\,\ls, \\
         \lt &= \pm \sqrt{\frac{k_{\sigma}}{k_{t}}} \frac{n_{y}q_{y}}{n_{2}(n_{1}+n_{2})\,\ell_{\rm AdS}^{2}+n_{y}q_{y}}\,\ls, \\
         \cu &= -\,(n_{1}+n_{2})\,\frac{\sqrt{-2\,k_{\sigma}n_{2}\,(n_{1}+n_{2})\big(n_{2}(n_{1}+n_{2})\,\ell_{\rm AdS}^{2}+2\,n_{y}q_{y}\big)}}{n_{2}(n_{1}+n_{2})^{2}\,\ell_{\rm AdS}^{2}+n_{y}q_{y}(n_{1}+3\,n_{2})}\,\cs, \\
         \cy &= -\,\frac{n_{y}\Upsilon}{a}\,\frac{\sqrt{-2\,k_{\sigma}n_{2}\,(n_{1}+n_{2})\big(n_{2}(n_{1}+n_{2})\,\ell_{\rm AdS}^{2}+2\,n_{y}q_{y}\big)}}{n_{2}(n_{1}+n_{2})^{2}\,\ell_{\rm AdS}^{2}+n_{y}q_{y}(n_{1}+3\,n_{2})}\,\cs,
          \\
         \ct &= \pm \sqrt{\frac{k_{\sigma}}{k_{t}}} \frac{n_{y}q_{y}(n_{1}-n_{2})}{n_{2}(n_{1}+n_{2})^{2}\,\ell_{\rm AdS}^{2}+n_{y}q_{y}(n_{1}+3\,n_{2})}\,\cs.
      \end{aligned}
   \end{equation}
   Note that $c_{\sigma}, l_{\sigma}, k_{\sigma}$ and $k_{t}$ can be rescaled to $1$.

\section{Holomorphic null gauging cohomology}\label{sec:sss}
As anticipated, we will now use standard BRST methods \cite{Chung:1992mj,Figueroa-OFarrill:2025nmo} to quantise the null gauged WZW model describing the $\zeta$-deformation. This involves computing the cohomology of the nilpotent operator ${\cal Q}$ of eq.~\eqref{eq:BRSTch}, which is crucial to understand which states (or operators) in the theory are gauge invariant.

One of the beautiful features of two dimensional conformal field theories is the operator formalism. This turns out to be particularly useful for the calculation of BRST cohomology, since both the Hilbert space of the theory as well as the BRST differential itself admit very concrete representations. In this section we will focus on the null-gauging BRST cohomology. Note that since all our analysis is restricted to the $\SU 2 \times \U1 $ sector of the sigma model we will not look at the ``standard'' BRST cohomology associated to gauge fixing ${\rm Diff}\times {\rm Weil}$. We leave the latter analysis for future work, when we will look at the full string sigma model including fermions and company.

\paragraph{}
We are now fixing the gauge $A^{\rm L}=A^{\rm R}=0$ and include the $t$ and $\sigma$ fields in the calculation, in similar fashion to sec.~\ref{sec:sugraspec}. We need to implement the BRST constraint, which fixes the physical Hilbert space to
\mt {{\cal H}_{{\rm phys}}= \frac {\ker \,{\cal Q}}{{\rm Im}\, {\cal Q}},}
with the BRST operator ${\cal Q}$ defined in eq.~\eqref{eq:BRSTch}. In this section we will compute the holomorphic sector of the null-gauging BRST cohomology only, namely
\mt {{\cal H}= \frac {\ker \,Q}{{\rm Im}\, Q},}
where $Q=:cJ:_0$. It will be clear from the calculation that the anti-holomorphic sector which computes $\ov{\cal H}$ is essentially the same, and we will not repeat the details. Our analysis closely follows that of ref.~\cite{Figueroa-OFarrill:2025nmo}. The strategy to compute the BRST cohomology will be to filter the complex and set up a spectral sequence. We refer the reader to ref.~\cite{McCleary2001} for a comprehensive treatment of spectral sequences. For a more concise, but especially useful and physics-motivated review, we recommend the appendices of ref.~\cite{Figueroa-OFarrill:2025nmo}. 

   \subsection{The setup}
   Let us begin by introducing the setup of the computation.
   \begin{itemize}
       \item The gauge fixing procedure involves the introduction of a weight $(1,0)$ $(b,c)$ ghost system, with their own CFT. 
       \item The $\SU 2 \times {\rm U}(1)$ sector is the usual WZW model introduced in sec.~\ref{sec:SL2SU2U14WZW}. 
       \item There are two additional free bosons: $t$ and $\sigma$. 
   \end{itemize}
   In order to tackle this problem, we will use the Wakimoto free field realisation of the $\SU 2$ WZW model at level $k$ based on a weight $(1,0)$ bosonic $(\beta,\gamma)$ system and a free compact boson $X$ \cite{Wakimoto:1986gf}. The relevant currents in our theory admit the following expansions on the plane in terms of the coordinate $u= e^z$:
   \mt {i \del X &= \sum _{n}u^{-n-1}x_n, \quad j_ \sigma = \sum _{n}u^{-n-1}\jsm n,\quad  j_t = \sum _{n}u^{-n-1}\jtm n, \nl
   \beta = \sum _n& u^{-n-1}\beta _n, \quad \gamma= \sum _n u^{-n}\gamma _n, \quad b = \sum _n u^{-n-1}b _n, \quad c= \sum _n u^{-n}c_n,
   }
   with $j_{\sigma}$ and $j_{t}$ defined in eq.~\eqref{eq:currentssigmat}. The commutation relations of the modes are 
   \mt{[x_m,x_n] = m \,\delta _{m+n,0}, \quad& [\jsm m, \jsm  n ]=  k_\sigma m \, \delta _{m+n,0}, \quad [\jtm m, \jtm n ]= -k_t m\,\delta _{m+n,0}\nl 
   [\gamma_m, \beta _n ] &= \delta_{m+n,0}, \quad \{b_m, c_n \} = \delta _{m+n,0}.
   } 
   The $bc$-ghost vacuum $\ket 0_{bc}$ and $\beta \gamma$-vacuum $\ket 0 _{\beta \gamma}$ satisfy
   \mt {b_{n\geq 0}\ket 0 _{bc}= c_{n>0}\ket 0 _{bc}=0, \quad \beta _{n\geq 0}\ket 0 _{\beta \gamma}= \gamma_{n>0}\ket 0_{\beta \gamma}=0,}
   while the free boson oscillators act on states according to eq.~\eqref{eq:eigenvaluessigmat} and eq.~\eqref{eq:Psigma}:
   \mt {\jsm {n>0} \ket {p_\sigma,w_\sigma}&=0, \quad \jsm 0 \ket {p_\sigma,w_\sigma}= P_\sigma\ket {p_\sigma},\nl 
       \jtm {n>0} \ket {E}&=0, \quad \jtm 0 \ket {E}= E\ket {E}.}
    As explained in sec.~\ref{sec:sugraspec}, the BRST charge is 
    \begin{equation}
        Q= :cJ:_{0} =  :c\,\Big(\lu\,j_{\rm su}^3+ \ls\,j_ \sigma+\lt j_t\Big):_0, 
    \end{equation}
    which admits the explicit mode expansion    \begin{equation}\label{eq:BRSTD}
        Q= \sum_k c _{-k}( \lu j_{{\rm su}\,k}^3+\ls \jsm  k+\lt \jtm k).  
    \end{equation}
    
    \paragraph{}
   The free field realisation for the $\SU 2 $ sector was first described in ref.~\cite{Wakimoto:1986gf}. Here we follow the conventions of ref.~\cite{Bernard:1989iy}. The usual currents which one typically uses to construct the irreducible highest weight $\widehat{\mathfrak{su}}(2)_k$ modules can be written in terms of free fields as 
   \mt{
           j_{\rm su}^+ &=\beta, \\ 
           j_{\rm su}^3 &=:\beta \gamma: + \sqrt{\frac{k+2}2}\,i \del X, \\ 
           j_{\rm su}^- &= - :\gamma^2 \beta :-\,2 i \,\sqrt {\frac {k+2}2}\,\del X\gamma - k\,\del \gamma .\label{eq:freecurrs}
   }
   We will only need $j_{\rm su}^3$. Note that we normalise $X$ according to ref.~\cite{Bernard:1989iy}, namely 
   \mt{x_{n>0} \ket {p_X}&=0,\quad x_0\ket{p_X}= \sqrt {\frac 2{k+2}}\,p_X\ket {p_X}, }
   where $p_X$ is chosen to be a half-integer. This normalisation has essentially no effect on the calculation other than imposing the correct quantisation conditions on the eigenvalues of the zero mode $j_{\rm su}^3{}_0$.

   \paragraph{}
   We now have all the ingredients to set up the spectral sequence machinery. The advantage of taking this approach is that the calculation is broken down into digestible steps. 
   
   \subsection{Filter the complex}
   The first step is to filter the complex in a useful way. We do this in similar fashion to ref.~\cite{Figueroa-OFarrill:2025nmo}.
   \begin{itemize}
       \item Since the Fock modules are built by acting with oscillators on the relevant highest weight/vacuum states, we will assign filtration degrees $(\dg)$ to oscillator modes, which will induce degrees on the descendants in the module. 
       \item The states which have not been multiplied by any oscillator mode will be assigned degree $0$. 
   \end{itemize}
    As an example, suppose some generic mode $\lambda_n $ is declared to have degree $\dg \,\lambda _n= q $, and suppose this acts on a state $\ket h _\lambda$ of degree 0, then the vector 
    \mt {\ket \Psi=\lambda _{-n_1}^{p_1}\lambda _{-n_2}^{p_2}\ldots \lambda _{-n_m}^{p_m}\ket h_\lambda }
    will have degree 
    \mt {\dg\, \ket \Psi = q(p_1+p_2+\ldots +p_m).}
    With this grading in mind we will define the filtration as 
    \mt {F^p C= \bigoplus_{n\geq p}\dg^n C,\quad \dg^n C = \{x\in C| \dg\, x= n\},}
    where $C$ is the complex. Note that we will also view $C$ as a graded vector space, where the grading is induced by $bc$-ghost number. We choose the convention where $c$ oscillators have ghost number $+1$ and $b$ modes have ghost number $-1$. We will denote the module of ghost number $n$ by $C^n$. It is crucial to distinguish the filtration degree from the ghost number degree, as both play important roles in the calculation. 

    \paragraph{}
   Before writing down the filtration we will have to manipulate some expressions. It is convenient to introduce the null current 
   \begin{equation}
       K= \lu\sqrt {\frac k2}\,i \del X+\ls j_\sigma  +\lt j_ t.
   \end{equation}
   By null, we mean here that the modes of $K$ commute with each other thanks to the null condition~\eqref{eq:nullcond}:
   \begin{equation}
       \begin{split}
           [K_m,K_n]= \left (\frac{1}{2}\,k\lu^2+k_\sigma\ls^2  -k_t\lt^2\right )m\,\delta _{m+n,0}=0.
       \end{split}
   \end{equation}
   Similarly, one can introduce a ``dual'' null current 
   \begin{equation}
       \widetilde K= \lu\sqrt {\frac k2}\,i \del X-\ls j_\sigma  -\lt j_t. 
   \end{equation}
   Note that crucially the modes of these two currents do not commute:
   \mt {[K_m,\widetilde K _n]= \lambda m\,\delta _{m+n,0}, \quad {\rm where}\quad \lambda = \frac{1}{2}\,k\lu^2 - k_\sigma\ls ^2 + k_t\lt ^2 \neq 0.\label{eq:Kcomm}}
   The purpose of introducing these extra bosonic currents is to rewrite the BRST differential \eqref{eq:BRSTD} as 
   \mt {Q= \sum _{n}c_{-n}\left [\lu :\beta \gamma:_n +\frac 12 \left (\sqrt {1 + \frac 2 k}+1  \right )K_n +\frac 12 \left (\sqrt {1 + \frac 2 k}-1  \right )\widetilde K_n\right], 
   }
   where we used the expression~\eqref{eq:freecurrs}. We can finally spell out the details of the filtration. The various modes are assigned degrees as follows:
   \begin{equation}
       \begin{split}
           \dg c_n&=\dg \widetilde K_{n\neq 0}=+1, \nl 
           \dg b_n&= \dg  K _{n\neq 0}=-1,\nl
       \end{split}
   \end{equation}
   and all the other modes have vanishing degree. We stress that this choice is compatible with the commutation relations of the modes. In addition, we see that the differential whose cohomology we wish to compute splits into three components which raise the filtration degree by different integer amounts:
   \begin{subequations}\label{eq:Ddecomp}
       \begin{align}
           Q &= Q_0 + Q_1 + Q_2, \nl
           Q_0 & = \frac 12 \left (\sqrt {1 + \frac 2 k}+1  \right )\sum_{k\neq 0}c_kK_{-k}, \label{eq:Ddecomp0}\nl
           Q_1 &= \frac 12 \left (\sqrt {1 + \frac 2 k}+1  \right )c_0K_0+\frac 12 \left (\sqrt {1 + \frac 2 k}-1  \right ) c_0\widetilde K_0 +\lu \sum _kc_{-k}:\beta\gamma:_k, \label{eq:Ddecomp1}\nl
           Q_2& = \frac 12 \left (\sqrt {1 + \frac 2 k}-1  \right ) \sum_{k\neq 0}c_{k}\widetilde K_{-k}. \label{eq:Ddecomp2}
       \end{align}
   \end{subequations}
   Note that in order for the spectral sequence to exist and converge, we must ensure that the differential~\eqref{eq:BRSTD} preserves the filtration, namely 
   \mt {Q(F^pC)\subset F^p C.}
   This condition is equivalent to the fact that no component of $Q$ lowers the filtration degree. Finally, note that the module of filtration degree $p$ can be written as the quotient
   \mt {{\rm deg}^pC= \frac {F^pC}{F^{p+1}C}\,.}
   Having written down a filtration, we are finally ready to use the powerful spectral sequence machinery. 

    \subsection{Definitions}
   Before moving on to the concrete calculation, we will briefly introduce the main objects involved. The advantage is that the cohomology of a ``complicated'' complex, in our case $(C,Q)$, is replaced with a sequence of simpler cohomologies of the complexes $(E^{p,q}_r,d_r)$, where the index $r$ conventionally labels the ``pages'' of the spectral sequence. We again refer the interested reader to ref.~\cite{McCleary2001} for a thorough treatment of the subject.

   The pages of the spectral sequence are defined in terms of the differential $Q$ and the filtration $F$. More specifically,  $E^{p,q}_r$ is the quotient
     \mt {E_r^{p,q}= \frac {Z^{p,q}_r}{Z^{p+1,q-1}_{r-1}+ B^{p,q}_{r-1}},\label{eq:Epqdef}}
    where we follow the standard notation from ref.~\cite{McCleary2001}
   \mt {
   Z^{p,q}_r&=\{x\in F^pC^{p+q}\big |Qx\in F^{p+r}C^{p+q+1}\}, \nl 
   B^{p,q}_r&= \{Qx\in F^{p}C^{p+q}\big | x\in F^{p-r}C^{p+q-1}\}.\label{eq:defspaces} 
   }
   The differential $d_r$ is the map induced by $Q$ on these spaces, namely 
   \mt {
   d_r: E^{p,q}_r &\longrightarrow E^{p+r,q-r+1}_r\nl
   [x]&\mapsto [Qx],
   }
   note that this is well defined since $Q(Z_{r-1}^{p+1,q-1})=B_{r-1}^{p+r,q-r+1}$. 

   One of the most important features of this construction is that the $(r+1)^{\rm th}$ page is isomorphic to the cohomology of the $r^{\rm th}$ page with respect to $d_r$:
   \mt {E^{p,q}_{r+1}\cong H_{d_r}(E^{p,q}_r). }
   A central part of our argument will be to notice that the spectral sequence we employ \textit{collapses at page $R$}. More precisely, this means that there is a module, typically denoted by $E^{p,q}_\infty$, and a finite positive integer $R$ such that
   \begin{equation}
       E^{p,q}_{r>R}\cong E^{p,q}_\infty.
   \end{equation}
   The key result which will allow us to compute the cohomology is that\footnote{It is typically said that the spectral sequence \textit{converges to} $\dg^p H^{p+q}_D(C)$. This is not true unless the specific filtration satisfies some non-trivial properties. We comment on this issue in app.~\ref{app:bound}.}
   \mt {E_\infty ^{p,q}\cong \dg^p H^{p+q}_Q(C),\label{eq:conv}}
   where the filtration degree on the cohomology is induced by the filtration degree on the complex $C$. We can therefore recover the full cohomology from the modules $E_\infty ^{p,q} $.\\

   We will now compute the cohomology page by page until the spectral sequence collapses. 
   
   \subsection{\texorpdfstring{0$^{\rm th}$}{0th} page}
   The $E_0$ vector spaces are given purely in terms of the filtration data
    \begin{equation}
       E_0^{p,q}= \frac {Z_0^{p,q}}{Z_{-1}^{p+1,q-1}+B_{-1}^{p,q}}=\frac {F^{p}C^{p+q}}{F^{p+1}C^{p+q}}= \dg^pC^{p+q}.
    \end{equation}
    With this in mind, one needs to understand the action of $d_0$, which corresponds to the induced action of~$Q$. In our case, this is particularly simple. Looking at the decomposition \eqref{eq:Ddecomp}, we see that $Q_{1,2}$ raise the filtration degree by $+1$ and $+2$ respectively. Hence their contribution is quotiented out and we find
    \mt {E_0^{p,q}= \dg ^p C^{p+q}, \quad d_0= Q_0.} 
    We can now move onto the first page.
    
   \subsection{\texorpdfstring{1$^{\rm st}$}{1st} page} 
   The first step is to compute $E_1^{p,q}$ by looking at the $d_0=Q_0$ cohomology. Notice that this is significantly simpler than computing the full cohomology of $Q$. We do so using the Kugo-Ojima quartet mechanism~\cite{Kugo:1979gm}. The calculation is a fairly standard argument and we spell out more details in app.~\ref{app:d0coho}. The result is that the only non-vanishing vector spaces at page 1 are
   \mt {
   E_1^{0,0} &\cong  M_{\beta \gamma }\otimes \mathbb C\ket 0 _{bc}\otimes H_{K,\widetilde K}, \nl 
   E_1^{1,0}&\cong M_{\beta \gamma}\otimes \mathbb C \ket 1_{bc}\otimes  H_{K,\widetilde K}.\label{eq:mapchain}
   }
   Let us explain the notation used in eq.~\eqref{eq:mapchain}.
   \begin{itemize}
       \item $M_{\beta \gamma}$ is the full Fock space built out of $\beta$ and $\gamma$ modes acting on the $\beta\gamma$-vacuum $\ket 0_{\beta \gamma}$. 
       \item The state $\ket 1_{bc}= c_0\ket 0_{bc}$ is purely a notational shortcut. 
       \item The space $H_{K,\widetilde K}$ denotes the direct sum of states in the Fock space of the free bosons which do not involve any negative frequency modes of $K$ or $\widetilde K$. These are states of the form 
       \mt {\ket \Psi= \sum _{n=1}^Na_n \ket {K^n,\widetilde K^n},}
       where $a_n$ are constant coefficients and 
       \mt {K_0 \ket {K^n,\widetilde K^n}=K^n \ket {K^n,\widetilde K^n}, \quad \widetilde K_0 \ket {K^n,\widetilde K^n}= \widetilde K^n\ket {K^n,\widetilde K^n}. \label{eq:eigenvaluesK}}
   \end{itemize}

   The next step is to compute $d_1$. Recall that this is done by understanding the map induced by $Q$:
   \begin{equation}
       d_1=[Q(-)]: E^{p,q}_1\rightarrow E^{p+1,q}_1.
   \end{equation}
   A class $[x]\in E_0^{p,q}$ can be represented by its component of filtration degree $p$, namely $[x]=[x_p]$. This is in $\ker d_0$ if and only if $Q_0x_p=0$. In addition, we find that the same representative $x_p$ can be used to represent a class in $E_1^{p,q}$. The latter observation is not generally true when $r>1$, and a representative of a $d_r$ cohomology class typically needs to be corrected appropriately to represent an honest $E_{r+1}$ class. This will not be an issue for us. We can now look at the effect of each component of $Q$ on a general $E_1$ class represented by $x_p$
   \begin{enumerate}
       \item[\underline{$Q_0$}: ] The 0$^{th}$ differential acts trivially because we choose a representative with $Q_0 x_p=0$.
       \item[\underline{$Q_1$}: ] The expression of $Q_{1}$ is given in eq.~\eqref{eq:Ddecomp1}. It is convenient to zoom into the action of 
       \begin{equation}
           Q^-_1= \sum _{k>0}c_{-k}:\beta \gamma:_k,\quad Q^+_1=\sum _{k>0}c_k:\beta \gamma:_{-k}.
       \end{equation}
       Both operators satisfy $\{Q_0,Q^\pm_1\}=0$. We consider the representative $x_p\in Z_1^{p,q}$, the action of $Q^-_1$ maps $x_p$ into a $Q_0$-boundary. Schematically, this is because $Q^-_1$ involves the negative frequency oscillators $c_{-k}$, which do not appear in the representatives of eq.~\eqref{eq:mapchain}\footnote{ To see this more precisely, one has to look at the details in app,~\ref{app:d0coho}. The idea is that $Q^-_1$ maps the $\cK$ (see eq.~\eqref{eq:Kdef} for the definition of $\cK$) eigenspace with eigenvalue $n$ into eigenspaces with strictly larger eigenvalues, while still being annihilated by $Q_0$. Then, by the KO mechanism discussed in app.~\ref{app:d0coho}, any state with positive $\cK$ eigenvalue is a $Q_0$-boundary.} and thus it automatically vanishes in $H_{Q_0}(E_0^{p+1,q})\cong E_1^{p+1,q}$. On the other hand $Q_1^+$ kills $x_p$ automatically. To conclude, both $Q_1^\pm$ vanish identically on $E_1^{p,q}$. The only terms with a potentially non-trivial action are then the ones proportional to $c_0$.
       \item[\underline{$Q_2$}: ] Recall the definition
       \begin{equation}
           E_1^{p+1,q}= \frac {Z_1^{p+1,q}}{Z_0^{p+2,q-1}+ B_0^{p+1,q}},
       \end{equation}
       and according to eq.~\eqref{eq:defspaces} we have $Z_0^{p+2,q-1}= F^{p+2}C^{p+q+1}$. But $Q_2$ raises the filtration degree by~2 so its image lands exactly in $Z_0^{p+2,q-1}$, and it is thus also trivial on $E_1^{p,q}$. 
   \end{enumerate}
   Finally, we get an explicit expression for $d_1$:
   \begin{equation}
       d_1= \frac 12 \left (\sqrt {1 + \frac 2 k}+1  \right )c_0K_0+\frac 12 \left (\sqrt {1 + \frac 2 k}-1  \right ) c_0\widetilde K_0 +\lu c_{0}:\beta \gamma:_0.
   \end{equation}
   Note a nice consistency check: $Q_1^2\neq 0$ but $d_1^2=0$.

   \subsection{\texorpdfstring{2$^{\rm nd}$}{2nd} page}
   To compute the second page we must compute the $d_1$ cohomology. This can be done directly in the $d_0$ cohomology. Namely, if we pick a representative $[x_p]\in E_0^{p,q}$, the kernel of $d_1$ is given by 
   \mt {[d_1x_p]= d_0[y_{p+1}]= [Q_0 y_{p+1}],}
   where $[y_{p+1}]\in E_0^{p+1,q-1}$, which then means that we need 
   \mt {d_1 x_p= Q_0y_{p+1}.}
   Note that this simplifies because we pick representatives in $E_0$ which already have definite filtration degrees. The differential $d_1$ acts block diagonally on the representatives \eqref{eq:mapchain}: 
   \mt {
   d_1 M_{\beta \gamma }^N\otimes \ket 0 _{bc}\otimes H_ {K,\widetilde K} &= \left(\frac 12 \left (\sqrt {1 + \frac 2 k}+1  \right )K+\frac 12 \left (\sqrt {1 + \frac 2 k}-1  \right ) \widetilde K +\lu N\right)M_{\beta \gamma }^N\otimes \ket 1 _{bc}\otimes H_{K,\widetilde K},\nl
   d_1M_{\beta \gamma}\otimes \ket 1_{bc}\otimes H_ {K,\widetilde K}&=0,\label{eq:d1acn}
   }
   where in the first line we are denoting by $M_{\beta \gamma }^N$ the $N$-$\beta \gamma$ ghost number eigenspace in $M_{\beta\gamma}$, which appears because $:\beta \gamma:_0$ is the ghost number operator up to conventions. Eq.~\eqref{eq:d1acn} means in particular that ${\rm Im}\,d_1$ lies in the space of representatives of eq.~\eqref{eq:mapchain}, hence $d_1x_p$ can never be the $Q_0$-boundary of a non-trivial element\footnote{More specifically, according to the discussion in app.~\ref{app:d0coho}, we see that ${\rm Im}\,  d_1\subseteq \ker \cK$, but we also know that $Q_0$ preserves $\cK$ eigenspaces and $Q_0$ vanishes on $\ker \cK$, so $d_1x_p$ cannot be the boundary of a non-trivial element $y_{p+1}\neq0$.}. Thus $y_{p+1}=0$. We have then computed the $d_1$ cohomology, more explicitly
   \mt {
   E_2 ^{0,0}&\cong \left \{ M_{\beta \gamma }\otimes \ket 0 _{bc}\otimes H _{K,\widetilde K}\,\bigg |\, \frac 12 \left (\sqrt {1 + \frac 2 k}+1  \right )K+\frac 12 \left (\sqrt {1 + \frac 2 k}-1  \right ) \widetilde K +\lu N=0 \right \}, \nl 
   E_2^{1,0}&\cong \left \{M_{\beta \gamma}\otimes \ket 1_{bc}\otimes H_{K,\widetilde K}\, \bigg | \frac 12 \left (\sqrt {1 + \frac 2 k}+1  \right )K+\frac 12 \left (\sqrt {1 + \frac 2 k}-1  \right ) \widetilde K +\lu N=0 \right \},
   }
   where again $N$ is the $\beta\gamma$-ghost number. The $E_2^{0,0}$ page result is a consequence of the fact that $d_1$ is block diagonal on the representatives. In addition, we also know that $E_1^{-1,0}\cong 0$. The expression for $E_2^{1,0}$ comes from the fact that $d_1$ annihilates the entire space of representatives, however, any vector with 
   \mt {\frac 12 \left (\sqrt {1 + \frac 2 k}+1  \right )K+\frac 12 \left (\sqrt {1 + \frac 2 k}-1  \right ) \widetilde K +\lu N\neq 0,}
   will be an element of ${\rm Im}\left (d_1: E_1^{0,0}\longrightarrow E_1^{1,0}\right )$.

   The next step of the calculation is to compute $d_2$. Fortunately, this is trivial. Recall
   \mt {
   d_2: E_2^{p,q}\longrightarrow E_2^{p+2,q-1},
   }
   but then 
   \mt {
   d_2:E_2^{0,0}\longrightarrow E_2^{2,-1}=0, \quad d_2:E_2^{1,0}\longrightarrow E_2^{3,-1}=0,
   }
   so in fact $d_2=0$. In particular, the same ``counting argument'' gives the general formula 
   \mt {
   d_{r> 1}=0, 
   }
   and the spectral sequence collapses on the second page, yielding the isomorphisms 
   \mt {
   E_\infty ^{0,0}\cong E_2 ^{0,0}, \quad E_\infty ^{1,0}\cong E_2^{1,0}.  
   }
   By convergence of the spectral sequence we can reconstruct the full cohomology, which is given explicitly by 
   \mt{
   H_Q(C)\cong \left \{ M_{\beta \gamma}\otimes (\mathbb C\ket 0 _{bc}\oplus\mathbb C \ket 1 _{bc})\otimes H_ {K, \widetilde K}\bigg | \frac 12 \left (\sqrt {1 + \frac 2 k}+1  \right )K+\frac 12 \left (\sqrt {1 + \frac 2 k}-1  \right ) \widetilde K +\lu N=0 \right \},\label{eq:fullcoh}
   }
   where $N$ is the $\beta \gamma$-ghost number. \\

   The result in eq.~\eqref{eq:fullcoh} tells us that the full cohomology corresponds to states which are annihilated by the $J_0$ modes of the gauge current.  In addition we see that all descendants involving $bc$ ghost oscillators are quotiented out, together with those involving $K$ and $\widetilde K$ oscillators. Only bosonic oscillators transverse to $K,\widetilde K$ can appear in non-trivial co-cycles. The anti-holomorphic sector is identical to the calculations we have just performed, one has to identify the analogues of the $K$ and $\widetilde K$ currents and perform exactly the same sequence of steps, the only difference is that the $y^7$-field will appear in the definition of $K, \widetilde K$.

\section{Conclusion} \label{sec:ccl}
The goal of this paper was to make the first steps towards understanding the worldsheet theory underlying the deformations of ref.~\cite{Eloy:2021,Eloy:2023,Eloy:2023acy,Eloy:2024lwn}. We have done so by studying the sector of the sigma model which gets deformed by the $\zeta$-deformation of ref.~\cite{Eloy:2023acy}. We exploited a well known construction which involves coupling a set of free fields to the undeformed model and then gauging an appropriate null subgroup of the isometries. In this framework, the deformation parameter appearing in the metric and $H$-flux corresponds to a particular non-linear combination of the gauging coefficients. Upon carefully examining the gauge invariance of the theory, we found that consistency of the CFT on a $T^2$ worldsheet partially lifts the deformation by ``quantising'' the deformation parameter. After identifying the supergravity states in the string spectrum, we showed that imposing appropriate BRST constraints recovers the Kaluza-Klein spectrum calculation of ref.~\cite{Eloy:2023acy} performed in type II supergravity. Finally, we used the Wakimoto free field realisation of the $\SU 2$ WZW model to compute the full BRST cohomology associated to the null gauging, and obtained a closed expression for the full set of gauge invariant states.

\paragraph{}
As anticipated in the introduction, much is left to do to understand perturbative string theory on these backgrounds. Let us list in the following some possible interesting future directions.
\begin{itemize}
    \item All the discussion of sec.~\ref{sec:gwzw} assumes that the free field $\sigma$ we have coupled to the original, undeformed, sigma model is compact. Recovering the correct sigma model metric and $B$-field crucially relies on gauge fixing $\sigma=0$. We showed that picking this gauge choice is equivalent to the existence of an orbit of large gauge transformations, whose consistency constrained the parameters of the gauge group. If one stops at the supergravity analysis, this simply fixes the periodicity of the $y^7$ direction as a function of the deformation parameter. However, gauge invariance on a $T^2$ worldsheet effectively lifts the deformation and fixes the deformation parameter to obey eq. \eqref{eq:diszeta}. The elephant in the room is that had we not assumed the compactness of $\sigma$, none of these constraints would have been imposed. Moreover, naively, the deformation would remain continuous. A natural question to ask is whether a more careful analysis of the supergravity background, perhaps similar to the one carried out in ref.~\cite{Bufalini:2021ndn}, could distinguish the two backgrounds or show that one of the two is inconsistent. 
    \item The series of papers \cite{Eloy:2021,Eloy:2023,Eloy:2023acy,Eloy:2024lwn} constructs several families of AdS$_3$ vacua, all of which are pure NSNS. It is natural to investigate which of these families correspond to gaugings (null or otherwise) of the WZW model. Some of them enjoy supersymmmetry enhancements and it would be of particular interest to study these enhancements from the worldsheet perspective.
    \item Some of the deformations described in ref.~\cite{Eloy:2023} appear to have a compact moduli space. More specifically, the authors identify the deformation parameters as the real components of the complex structure modulus $\tau$ of a $T^2$ fibration. They further note that the supergravity spectrum remains invariant under T-transformations of $\tau$. However, they also note that the S-transformation does not seem to leave the spectrum invariant. It is then conjectured that string winding modes which are outside the supergravity sector are expected to become light upon acting with the S-transformation, and thus the \textit{full string} spectrum should in fact remain invariant under the action of $\SL (2,\mathbb Z)$. A worldsheet realisation like the one presented here could provide a much clearer answer to such questions and is necessary to fully understand the topology of such moduli spaces.
    \item It would be particularly interesting to see whether the same kind of gauging can be applied to the free field realisation of the tensionless string sigma model describing strings on AdS$_3\times S^3\times {\rm T}^4$ in the tensionless limit \cite{Eberhardt:2018ouy}. This theory is very different from the Wakimoto free field realisation that we used here, hence there could be new obstructions. Similarly, the deformation could be further restricted or lifted by a different mechanism. Finally, control of the tensionless theory is required to understand the holographic interpretation of these deformations on Sym$^N(T^4)$.
\end{itemize}
We leave the investigation of these exciting new questions to future work. 

\section*{Acknowledgements}
We thank Jock McOrist, Nikolay Bobev, Moritz Kade and Henning Samtleben for useful discussions. We also thank José Figueroa-O'Farrill, Gabriel Larios, Girish Vishwa and Gabriele Tartaglino-Mazzucchelli for their feedback on the manuscript. M.G. is supported by the George P. and Cynthia Woods Mitchell Institute for Fundamental Physics and Astronomy at Texas A\&M University. While a substantial portion of this work was carried out, M.G. was also supported by the Australian Research Council (ARC) Discovery Project DP240101409, and a faculty start-up funding of G. Tartaglino-Mazzucchelli at UQ’s School of Mathematics and Physics.

\appendix

\section{Explicit computation of the supergravity spectrum} \label{app:speccomput}
We detail in this appendix how the deformed supergravity spectrum~\eqref{eq:spectrumshiftzeta} is obtained from the null gauged WZW model of sec.~\ref{sec:gwzw}, expanding the explanations given in sec.~\ref{sec:sugraspec}.

Highest weight states from the supergravity theory are labelled by the quantum numbers $h,j,m, \ov{m}, p_{7}, p_{\sigma}$ and $E$ introduced in sec.~\ref{sec:undefspec} and~\ref{sec:sugraspec}, which are constrained by the Virasoro condition~\eqref{eq:defVirasoroConstraintsSUGRA} and the BRST constraint~\eqref{eq:constraintBRST}. Solving eq.~\eqref{eq:constraintBRST} for $E$ and $p_{\sigma}$ gives
\begin{subequations}
   \begin{align}
      E &= -\frac{\lu\cs\,m+\ls\cu\,\ov{m}-\ls\cy\,\frac{p_{7}}{R_{y}}}{\lt\cs-\ls\ct},\\
      p_{\sigma} &= \frac{\lu\ct\,m+\lt\cu\,\ov{m}-\lt\cy\,\frac{p_{7}}{R_{y}}}{\lt\cs-\ls\ct}\,R_{\sigma}. \label{eq:constps}
   \end{align}
\end{subequations}
Plugging these expressions back into the Virasoro condition~\eqref{eq:defVirasoroConstraintsSUGRA} leads to
\begin{equation}
   \begin{aligned}
      0 &= -\frac{h(h-1)}{k} + \frac{j(j+1)}{k} + \frac{1}{2k_{y}R_{y}^{2}}\sum_{a=4}^{7} p_{a}^{2} \\
      &\quad + \frac{1}{2k_{t}k_{\sigma}\big(\lt\cs-\ls\ct\big)^{2}}\,\Bigg[\frac{1}{R_{y}^{2}}\,\cy^{2}\big(k_{t}\lt^{2}-k_{\sigma}\ls^{2}\big)\,p_{7}^{2} + \lu^{2}\big(k_{t}\ct^{2}-k_{\sigma}\cs^{2}\big)\,m^{2} \\
      &\qquad\qquad\qquad\qquad\qquad\quad + \cu^{2}\big(k_{t}\lt^{2}-k_{\sigma}\ls^{2}\big)\,\ov{m}^{2} + 2\,\lu\cu\big(k_{t}\lt\ct-k_{\sigma}\ls\cs\big)\,m\ov{m} \\
      &\qquad\qquad\qquad\qquad\qquad\quad - \frac{2}{R_{y}}\,\lu\cy\big(k_{t}\lt\ct-k_{\sigma}\ls\cs\big)\,p_{7}m - \frac{2}{R_{y}}\,\cu\cy\big(k_{t}\lt^{2}-k_{\sigma}\ls^{2}\big)\,p_{7}\ov{m}\Bigg],
   \end{aligned}
\end{equation}
which can be simplified using the null conditions~\eqref{eq:nullcond} and the constraints~\eqref{eq:matchsol} on the gauging parameters to reproduce the deformed background:
\begin{equation} \label{eq:virasoroapp}
   \begin{aligned}
      0 &= -\frac{h(h-1)}{\ell_{\rm AdS}^{2}} + \frac{j(j+1)}{\ell_{\rm AdS}^{2}} + \frac{1}{4R^{2}R_{y}^{2}}\sum_{a=4}^{7} p_{a}^{2} +\frac{\zeta^{2}}{4R^{2}R_{y}^{2}}\,p_{7}^{2} + \frac{\zeta^{2}}{4\ell_{\rm AdS}^{2}}\,(4+\zeta^{2})\,m^{2} + \frac{\zeta^{4}}{4\ell_{\rm AdS}^{2}}\,\ov{m}^{2} \\
      & \quad - \frac{\zeta^{2}}{2\ell_{\rm AdS}^{2}}\,(2+\zeta^{2})\,m\ov{m} - \frac{\zeta}{2RR_{y}\ell_{\rm AdS}}\,(2+\zeta^{2})\,p_{7}m + \frac{\zeta^{3}}{2RR_{y}\ell_{\rm AdS}}\,p_{7}\ov{m}.
   \end{aligned}
\end{equation}
This simplification used the following identity, which is derived using  eq.~\eqref{eq:nullcond} and~\eqref{eq:matchsol} successively,
\begin{equation}
   \begin{aligned}
      k_{t}k_{\sigma}\big(\lt\cs-\ls\ct\big)^{2} &= \big(k_{\sigma}\ls\cs - k_{t}\lt\ct\big)^{2} -\frac{k\lu^{2}\cy^{2}}{2}\,\bigg(\frac{k}{2}\,\frac{\cu^{2}}{\cy^{2}}+k_{y}\bigg) \\
      &= \lu^{2}\cy^{2}\,\frac{R^{2}\ell_{\rm AdS}^{2}}{\zeta^{2}}.
   \end{aligned}
\end{equation}
After some rearrangement, eq.~\eqref{eq:virasoroapp} reads
\begin{equation}
   \begin{aligned}
      h(h-1) &= j(j+1) + \frac{\ell_{\rm AdS}^{2}}{4R^{2}R_{y}^{2}}\sum_{a=4}^{7} p_{a}^{2} + \frac{1}{4}\bigg[\bigg(m+\ov{m}+(m-\ov{m})(1+\zeta^{2})-\zeta\,\frac{\ell_{\rm AdS}}{RR_{y}}\,p_{7}\bigg)^{2}\!\!\!\!- \!4\,m^{2}\bigg].
   \end{aligned}
\end{equation}
Solving this equation for $h$ reproduces the spectrum~\eqref{eq:spectrumshiftzeta} of the $\zeta$-deformed supergravity background.

\section{Spectral sequence details} \label{app:specsequdetails}
In this appendix we collect some extra details concerning the calculations in sec.~\ref{sec:sss}. 

   \subsection{Boundedness of the filtration}\label{app:bound}
   Eq. \eqref{eq:conv} is central to our argument, however, given a general filtration, it is not guaranteed to hold. It does however always hold when the filtration is \textit {bounded} (note that boundedness is not a necessary condition, but it is sufficient), namely when there exist finite integers $p_\pm$ such that 
   \mt {F^{p<p^-}C=C, \quad F^{p>p^+}C=0. }
   Although our filtration is clearly not bounded, we can show that it is bounded at each level in similar fashion to the analysis of ref.~\cite{FigueroaOFarrill:1988}. Let us introduce the operator 
   \mt {N= \sum _{n>0} \bigg[n(\beta _{-n}\gamma _n- \gamma _{-n}\beta _n+ b_{-n}c_n + c_{-n}b_n)+ \frac 1 \lambda (K_{-n}\widetilde K_n+ \widetilde K _{-n}K_n)\bigg],\label{eq:level} }
   where the constant $\lambda $ is the same as in equation \eqref{eq:Kcomm}. One can check that $N$ obeys the following commutation relation 
   \mt{[N, \chi _m]= - m \, \chi _m,}
   where $\chi _m$ can  be taken to be any one of the $b,c,\beta,\gamma,K$ or $\widetilde K$ modes. Crucially this also implies 
   \mt{[N,:\beta \gamma:_m]=- m\,:\beta \gamma:_m.}
   A calculation then automatically implies that 
   \mt {[N,Q]=0,}
   hence we can compute the cohomology on the $N$ eigenspaces. However, we see that the $N$ action corresponds to the usual level operator in string theory, namely on a generic descendant we have 
   \mt{N (\chi _{-p_1}^{n_1}\chi _{-p_2}^{n_2}\ldots \chi _{-p_q}^{n_q})\ket {{\rm primary}}= (n_1p_1+ n_2p_2+ \ldots+ n_qp_q)\chi _{-p_1}^{n_1}\chi _{-p_2}^{n_2}\ldots \chi _{-p_q}^{n_q}\ket {{\rm primary}}. }
   Since the $N$ eigenspaces are finite dimensional and the BRST differential commutes with $N$, we see that the cohomology can be computed level by level (which is not surprising) and that the filtration will be bounded at each level, namely, if $C_{ N}$ is a level eigenspace with eigenvalue $N$, we have 
   \mt {F^{-N}C_N=C_N, \quad F^{N}C_N=0,}
   this guarantees convergence of the spectral sequence at each level\cite{FigueroaOFarrill:1988,McCleary2001}. 

   \subsection{$d_0$ cohomology details}\label{app:d0coho}
   As anticipated, the $d_0$ cohomology is a standard application of the Kugo-Ojima (K.O.) mechanism \cite{Kugo:1979gm}. We will begin by recalling the basic idea, however, we yet again refer the interested reader to the appendix of ref.~\cite{Figueroa-OFarrill:2025nmo}. We are trying to compute the cohomology of the differential $Q_0$, we will introduce an operator $\widehat D_0$ and compute its anticommutator with $Q_0$
   \mt{\cK = \{Q_0,\widehat D_0\}.}
   By construction $\cK$ commutes with the differential, hence $Q_0$ preserves $\cK$-eigenspaces and the cohomology can be computed on each $\cK$ eigenspace. Consider a state $\ket \Lambda$ such that $\cK \ket \Lambda= \Lambda  \ket \Lambda  $ and $\Lambda  \neq 0$. Suppose that $Q_0$ annihilates $\ket \Lambda$, we have 
   \mt {\cK \ket \Lambda= \Lambda  \ket \Lambda  = Q_0\widehat D_0\ket \Lambda,
   }
   but this shows that $\ket \Lambda$ is a trivial class 
   \mt {\ket \Lambda  = \frac 1 \Lambda  Q_0\widehat D_0\ket \Lambda.}
   The KO quartet mechanism tells us that the cohomology can be computed on $\ker \cK$.

   We can now look at the concrete calculation. Firstly we will rescale $Q_0$. The numerical factor $\frac 12 \left (\sqrt {1 + \frac 2 k}+1  \right )$ does not affect the result, so we will replace $\frac 12 \left (\sqrt {1 + \frac 2 k}+1  \right )\rightarrow 1$. The rescaled differential is 
   \begin{equation}
       Q_0= \sum _{n\neq 0} c_{-n}K_n,
   \end{equation}
   and we also introduce 
   \begin{equation}
       \widehat D _0= \sum _{n\neq 0} b_{-n}\widetilde K _{n}.
   \end{equation}
   Firstly, note that $\widehat D_0$ is well defined on $E_0^{p,q}$ because it preserves the filtration degree. The anti-commutator gives us an expression for $\cK$ in terms of oscillator modes. A calculation shows  
   \begin{equation}\label{eq:Kdef}
       \begin{split}
           \cK=\{Q_0,\widehat D_0\} &= \sum _{n> 0}\bigg[\lambda n (b_{-n}c_n+c_{-n}b_n) +K_{-n}\widetilde K_{n} + \widetilde K _{-n}K_{n}\bigg],
       \end{split}
   \end{equation}
   where $\lambda$ is the usual constant of eq.~\eqref{eq:Kcomm}. Upon comparing with eq.~\eqref{eq:level} we see that $\cK$ counts negative mode oscillators of $K,\widetilde K,b$ and $c$. The KO mechanism tells us that the $Q_0$ cohomology can be computed on its Kernel, which corresponds to 
   \mt {\ker \cK = M_{\beta \gamma }\otimes (\mathbb C\ket 0 _{bc}\oplus \mathbb C \ket 1_{bc})\otimes H_{K,\widetilde K}.}
   In principle we should now compute the cohomology of $Q_0$ on $\ker \cK$, however we see that $Q_0$ annihilates all of $\ker \cK$, and since $Q_0$ preserves $\cK$ eigenspaces, none of these states can lie in the image of $Q_0$. Hence, the full $Q_0$ cohomology corresponds to eq.~\eqref{eq:mapchain}.

\bibliography{bib}

\end{document}